\documentclass[twocolumn, astrosymb]{aastex701}

\usepackage{graphicx}
\usepackage{amsmath}
\usepackage{adjustbox}

\usepackage{placeins}
\usepackage{afterpage}
\usepackage{epsfig}
\usepackage{natbib}
\usepackage{xcolor}
\usepackage[utf8]{inputenc}
\usepackage{hyperref}
\usepackage{subfig}
\usepackage{color,soul}
\usepackage{pifont}

\shorttitle{DIVE II: Stellar and ionized gas kinematics}
\shortauthors{Barba et al.}
\graphicspath{{./}{figures/}}

\newcommand{\dap}{\texttt{DAP}}
\newcommand{\ppxf}{\texttt{pPXF}}
\newcommand\oiii{[$\textrm{O}\scriptstyle\mathrm{~III}$]}
\newcommand\nii{[$\textrm{N}\scriptstyle\mathrm{~II}$]}
\newcommand\sii{[$\textrm{S}\scriptstyle\mathrm{~II}$]}
\newcommand\oi{[$\textrm{O}\scriptstyle\mathrm{~I}$]}
\newcommand{\Hi}{$\textrm{H}\scriptstyle\mathrm{~I}$}
\newcommand{\Hb}{H$\beta$}
\newcommand{\Ha}{H$\alpha$}

\defcitealias{delosreyes2023}{Paper I}

\begin{document}

\title{Dwarfs in Void Environments (DIVE) II: Stellar-gas kinematics}

\author[orcid=0009-0003-3401-3619]{Leonardo A. Barba}
\affiliation{Department of Astronomy, University of Massachusetts Amherst, 710 North Pleasant Street, Amherst, MA 01003, USA}
\affiliation{Department of Physics \& Astronomy, Amherst College, 25 East Drive, Amherst, MA 01002, USA}
\email[show]{lbarba@umass.edu}  

\author[orcid=0000-0002-4739-046X]{Mithi A.C. de los Reyes}
\affiliation{Department of Physics \& Astronomy, Amherst College, 25 East Drive, Amherst, MA 01002, USA}
\email{mdelosreyes@amherst.edu}

\author[orcid=0000-0002-8783-570X]{Dilys Ruan}
\affiliation{Department of Physics and Astronomy, Rutgers, The State University of New Jersey, Piscataway, NJ 08854, USA}
\email{druan@physics.rutgers.edu}  

\author[orcid=0000-0003-1809-6920]{Kyle Westfall}
\affiliation{University of California Observatories, University of California, Santa Cruz, 1156 High Street, Santa Cruz, CA 95064, USA}
\email{westfall@ucolick.org}

\author[orcid=0000-0002-0372-3736]{Alyson Brooks} 
\affiliation{Department of Physics and Astronomy, Rutgers, The State University of New Jersey, Piscataway, NJ 08854, USA}
\email{abrooks@physics.rutgers.edu}
 
\begin{abstract}
We present follow-up results from the Dwarfs in Void Environments (DIVE) survey, which obtained optical integral field spectroscopy of $N=17$ void and $N=12$ isolated field dwarf galaxies with stellar masses $10^7 < M_{\star}/M_{\odot} < 10^9$. Here, we build on the initial survey results to include new kinematic measurements of both the stellar and warm ionized gas components. We find that while the stellar component is often dispersion-dominated $\left(\langle v_{\rm{rot}}/\sigma\rangle_{\star}\sim0.81^{+0.02}_{-0.01}\right)$, the gas component is often rotation-supported $\left(\langle v_{\rm{rot}}/\sigma\rangle_{\rm{gas}}\sim1.63^{+0.01}_{-0.01}\right)$. We also find a void dwarf galaxy in which the stellar and ionized gas components are strongly kinematically misaligned (position angle offset $\sim136^{\circ}$), suggesting that misalignments in low-mass galaxies are driven primarily by local, rather than large-scale, environmental processes. We find no evidence of correlation between stellar-gas misalignment and global galaxy properties (e.g., stellar mass, star formation rate, stellar kinematic measurements, or warm ionized gas measurements), though we note our results are limited by small number statistics. While future work is still needed to understand the physical drivers of misalignments in isolated low-mass systems, the spatially resolved kinematic measurements presented in this study provide a benchmark for simulations of low-mass galaxies.
\end{abstract}


\section{Introduction} \label{sec:intro}
Galaxies are shaped by the environments in which they reside. Their evolution is driven both by internal processes and by external influences from their surroundings. In dense regions, frequent interactions and mergers accelerate their evolution \citep{dressler1980,peng2010}, while in lower-density environments, galaxies experience slowed growth and quieter merger histories \citep[e.g.,][]{goldberg2004,pustilnik2011,kreckel2012}. The least dense regions in our universe are cosmic voids, with densities of about $\sim10-20$\% of the mean matter density \citep{sheth2004,pan2012}. Due to their extreme isolation and less frequent interactions with other galaxies, the galaxies within voids provide a natural baseline for studying galaxy evolution in the absence of strong environmental effects that are present in galaxy groups and clusters. These void galaxies are particularly valuable for disentangling the relative roles of internal versus external processes on galaxy evolution.

Within void environments, low-mass ($M_{\star} \lesssim 10^9~M_{\odot}$) dwarf galaxies are of particular interest. As the dominant population of galaxies in the universe \citep{binggeli1990,ferguson1994}, dwarf galaxies are also the most susceptible to evolutionary influences due to their shallow gravitational potential wells. Consequently, they are highly sensitive both to internal processes such as stellar feedback which can drive outflows and turbulence \citep[e.g.,][]{dekel1986,maclow1999,governato2010,luo2025}, and to external processes such as gas accretion or mergers \citep[e.g.,][]{keres2005,sancisi2008,hopkins2009}. Studying dwarf galaxies in voids therefore offers a unique view into how low-mass systems evolve while minimizing the role of environment. 

Internal and external processes often disturb a galaxy's velocity fields, making kinematics a powerful diagnostic of the evolution of low-mass systems. The stellar and gaseous kinematic components trace different properties of a galaxy: stars reflect the longer-term effect of the overall gravitational potential \citep[e.g.,][]{binneytremaine2008}, while gas is more easily disrupted by both internal and external influences \citep[e.g.,][]{sancisi2008}. In more massive disk galaxies, both stars and gas are typically rotation-supported \citep[e.g.,][]{pessa2023,mccluskey2024}, whereas in ellipticals both are largely dispersion-dominated \citep[e.g.,][]{illingworth1981,cappellari2007}. In dwarf galaxies, stellar and gaseous kinematic components are more distinct, with stellar kinematics that are mostly dispersion-dominated \citep[e.g.,][]{simon2007,kirby2014,wheeler2017,delosreyes2023} and gas kinematics that are more often supported by rotation \citep[e.g.,][]{hunter2012,leaman2012,stilp2013}. 

Because the stellar and warm ionized gas components often respond differently to internal and external processes, their velocity fields can become decoupled. Significant misalignments between these two components therefore provide clear evidence of events that disrupt or redistribute angular momentum within a galaxy. Such misalignments have been widely investigated in both simulations and observations. Cosmological models show that external gas accretion, mergers, and feedback-driven gas removal (and re-accretion) can generate misalignments \citep{sales2012,vandevoort2015,duckworth2020}. Surveys have confirmed that these misalignments are common across galaxy populations, particularly in early-type galaxies, and are often interpreted as signatures of external accretion or dynamically disturbed systems \citep[e.g.,][]{kannappan2001,sarzi2006,davis2011,jin2016,pandya2017,bryant2019,duckworth2019,ristea2022,zhou2022,raimundo2023,zinchenko2023}. 

Despite these advances, studies of stellar-gas misalignments have concentrated primarily on massive galaxies in higher density environments, with only limited work extending out to low-mass galaxies or galaxies in under-dense voids. The stellar and gas kinematics of dwarf galaxies in cosmic voids provide a probe of how angular momentum is distributed in low-mass galaxies evolving in isolation. 

Tracing these kinematic features requires spatially resolved spectroscopy. The Dwarfs in Void Environments (DIVE) survey \citep[][hereafter \citetalias{delosreyes2023}]{delosreyes2023} addressed this by targeting low-mass galaxies in extremely under-dense regions of the nearby ($z < 0.03$) universe with the Keck Cosmic Web Imager (KCWI). This  sample provides an ideal opportunity to study the kinematics of dwarf galaxies while minimizing the effect of environment. \citetalias{delosreyes2023} presented integral field (IFU) spectroscopy for a sample of 17 dwarfs residing in cosmic voids and 12 ``field'' dwarfs with stellar masses ranging from $10^7$ to $10^9~M_{\odot}$, as well as measurements of the stellar kinematics in those systems. The authors find that most galaxies in the sample are primarily dispersion-dominated with no significant difference between the void and field samples. They also find no correlation between $(v_{\rm{rot}}/\sigma)_{\star}$ and distance to the nearest massive galaxy, suggesting that environmental effects are not required to produce dispersion-supported stellar kinematics in low-mass galaxies.

In this work, we build on \citetalias{delosreyes2023} by measuring the \textit{warm ionized gas} kinematics of void dwarf galaxies, with the goal of probing how internal and external processes shape their dynamical evolution. In Section \ref{sec:data}, we give a brief summary of the DIVE project, and we introduce the ancillary spectroscopy used to determine global galaxy properties. Section \ref{sec:methods} describes the analysis pipeline used to extract stellar and warm ionized gas kinematics from the IFU data and explains the procedures adopted to measure global galaxy properties. We present our kinematic measurements, as well as correlations between kinematic and global galaxy properties, in Section \ref{sec:results}. We discuss possible physical interpretations of our results in Section \ref{sec:disc}, and we summarize our conclusions in Section \ref{sec:conc}. Throughout this paper, we adopt a $\Lambda$CDM cosmology with $\Omega_m=0.31$ and $H_0=67.7 \rm{~km~s}^{-1}\rm{~Mpc}^{-1}$. 

\section{Data} \label{sec:data}
Our analysis is based on observations from the DIVE survey \citepalias{delosreyes2023}, which targeted a sample of nearby ($z < 0.03$) dwarf galaxies to study their spatially resolved stellar kinematics using KCWI, an optical IFU spectrograph on the Keck II telescope. We provide a brief overview of the sample selection, observational setup, and data reduction procedure carried out in \citetalias{delosreyes2023}. 

\subsection{Sample Selection} \label{subsec:sample}
The DIVE sample consists of dwarf galaxies classified as residing in void regions in \citet{douglass2018}. \citetalias{delosreyes2023} selected 19 void dwarf galaxies that evenly span a stellar mass range of $10^7-10^9~M_{\odot}$, prioritizing galaxies with the highest \oiii~$\lambda4363$ fluxes in each mass bin. In addition to the void sample, \citetalias{delosreyes2023} constructed a control sample of 12 dwarf ``field'' (non-void) galaxies with similar stellar masses to the galaxies in the void sample. These galaxies were selected to be nearby ($z<0.02$) with high \oiii~$\lambda4363$ fluxes and detectable \Hb~emission in the SDSS spectra. 

The voids were identified by \citet{douglass2018} using the Sloan Digital Sky Survey Data Release 7 (SDSS DR7; \citealt{abazajian2009}) galaxy catalog and the \texttt{VoidFinder} algorithm (\citealt{el-ad1997}; \citealt{hoyle2002}). \texttt{VoidFinder} constructs a volume-limited sample by selecting luminous galaxies ($M_r<-20$) and removing those that are isolated (defined by having a third-nearest neighbor $\gtrsim7~h^{-1}~\rm{Mpc}$ away). The remaining ``wall'' galaxies are binned into a 3-D grid, and empty grid cells are used to grow maximal spheres until bounded by four surrounding non-coplanar galaxies. Spheres larger than $10~h^{-1}~\rm{Mpc}$ are designated as voids and correspond to significantly under-dense regions. Spheres that overlap by more than 10\% in volume are merged together to form one larger void.

Since the publication of \citetalias{delosreyes2023}, an updated void catalog was published by \citet{douglass2023}, who re-implemented the \texttt{VoidFinder} algorithm on the same SDSS DR7 data, incorporating a slightly revised magnitude cut (from $M_r < -20.09$ at $z=0.1$ to $M_r < -20$ at $z=0.0$) and using the NASA-Sloan Atlas (NSA; \citealt{blanton2011}) as the parent catalog rather than the Korea Institute for Advanced Study Value-Added Galaxy Catalog (KIAS-VAGC; \citealt{choi2010}). 

\begin{figure}[t!]
    \centering
    \includegraphics[width=\columnwidth]{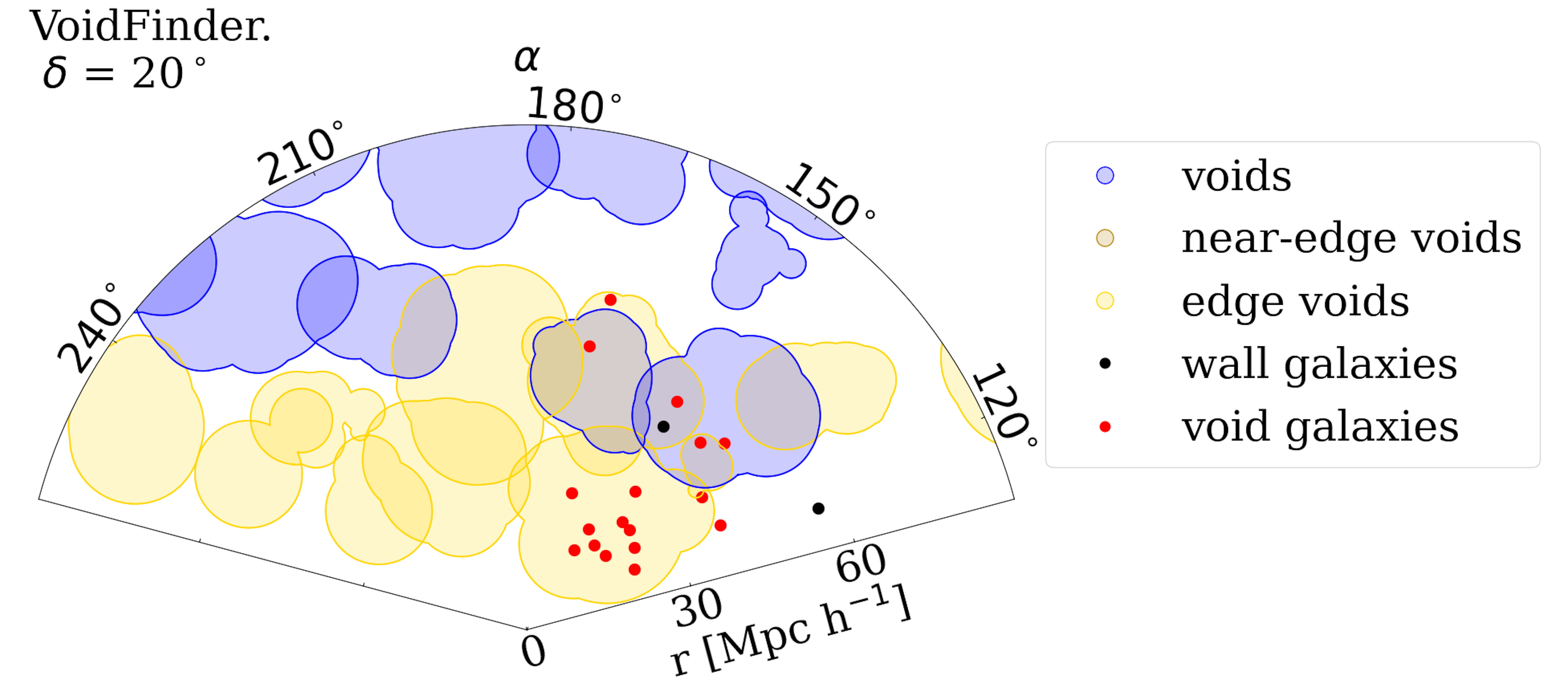}
    \caption{A 10 $h^{-1}$~Mpc thick slice of SDSS DR7 centered at a declination of $20^{\circ}$ (assuming a Planck 2018 cosmology). Red points mark the galaxies residing in voids, while black points represent the non-void galaxies. Blue shaded regions depict the intersection of all voids within the slice, while orange shaded regions depict edge voids as defined by \texttt{VoidFinder}. Figure adapted from \citet{douglass2023}.}
    \label{fig:void_sample}
\end{figure}

For completeness, we examine how the \citetalias{delosreyes2023} galaxies were re-classified in this updated catalog. Figure \ref{fig:void_sample} shows a 10 $h^{-1}$~Mpc thick slice through the SDSS DR7 volume, highlighting locations of cosmic voids (blue and yellow regions) along with the DIVE galaxies that were previously classified as void galaxies in \citetalias{delosreyes2023}. We re-analyzed these galaxies with \texttt{VoidFinder}\footnote{Using the version of \texttt{VoidFinder} from the Void Analysis Software Toolkit \citep[VAST;][]{douglass2022}.} to assess whether they still meet the void classification criteria given the updated catalog presented in \citet{douglass2023}. Galaxies that remained as void are shown in red, while those reclassified as non-void are shown in black. Table \ref{tab:data} lists the void and field dwarf galaxies selected for this study. We note that several galaxies (DIVE-ID: 1785212, 1782069, Pisces A, and Pisces B) that had been previously classified as void galaxies in the earlier catalog from \citet{douglass2018}  are no longer identified as such in the updated classification adopted by \citet{douglass2023}, and are therefore treated as field galaxies in this work. 

Along with the update to the \texttt{VoidFinder} catalog, \citet{douglass2023} also implement a second new algorithm to classify void regions, ZOnes Bordering On Voidness \texttt{ZOBOV} (\citealt{neyrinck2008}). This algorithm produces a 3-D Voronoi tessellation to estimate the local volume density in each Voronoi cell to find regions of under-density. \citet{zaidouni2025} show that void galaxies identified with \texttt{VoidFinder} exhibit properties consistent with expectations for void environments, whereas those selected with \texttt{ZOBOV} differ little from galaxies in denser regions. This may reflect the inclusion of wall and filament galaxies within voids found using \texttt{ZOBOV}. For this reason, we rely on the void classifications determined using the \texttt{VoidFinder} algorithm.

\begin{figure}[t!]
    \centering
    \includegraphics[width=1.05\linewidth]{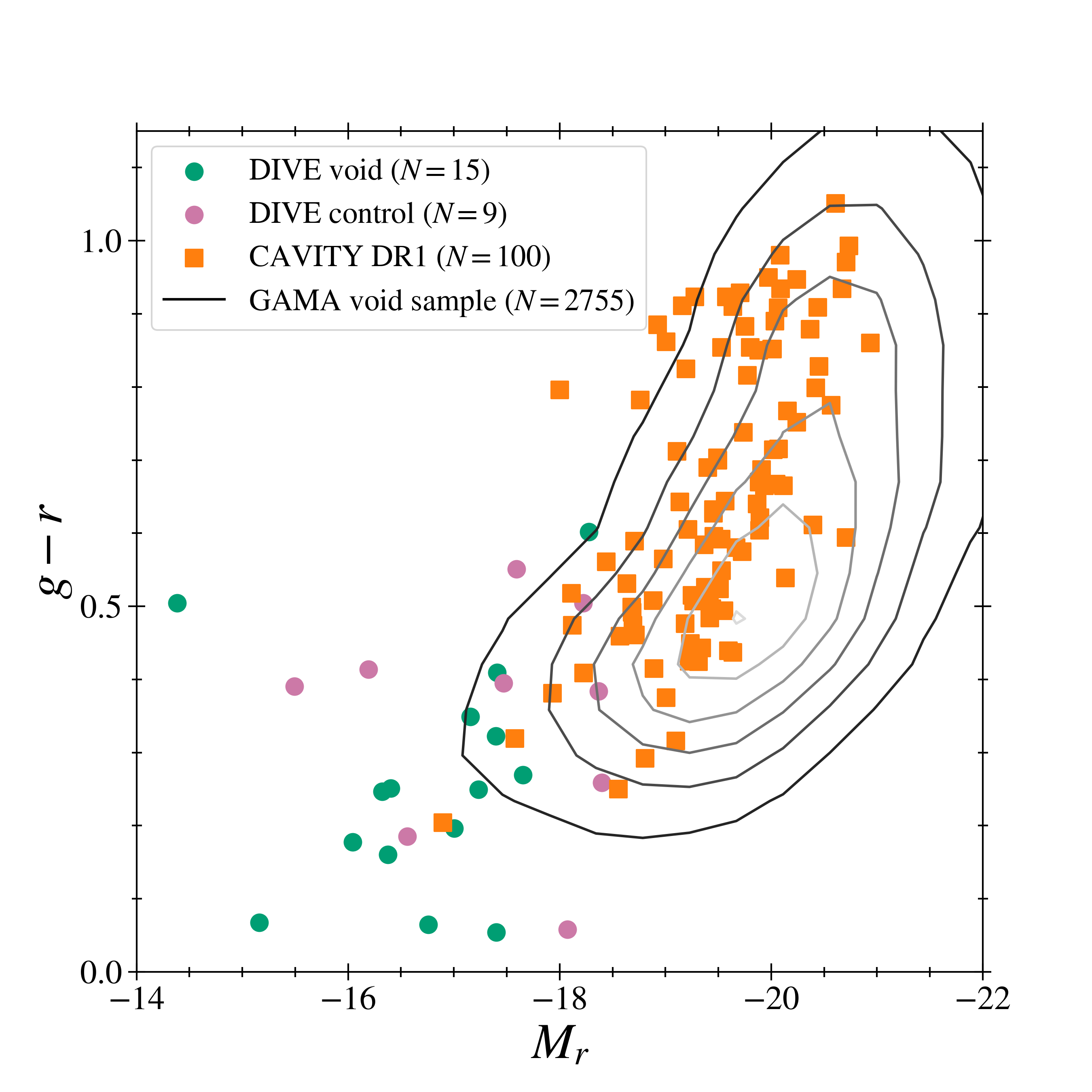}
    \caption{Color-magnitude diagram comparing galaxy samples from different void galaxy surveys. The void galaxy sample from \citet{penny2015} is shown in the gray contours, the CAVITY survey (\citealt{garcia-benito2024}) in orange squares, the DIVE void sample in green circles, and the DIVE field sample in magenta circles. The DIVE galaxies occupy a fainter and less massive regime, highlighting the survey's unique focus on low-mass systems in void environments.}
    \label{fig:sample}
\end{figure}

Compared to other surveys that specifically target spatially resolved void galaxy populations, such as the Calar Alto Void Integral-field Treasury surveY (CAVITY; \citealt{garcia-benito2024}), and other studies that include void galaxies, such as \citet{penny2015}---who examined the void galaxy sample in the Galaxies and Mass Assembly (GAMA) survey \citep{driver2009}---the DIVE sample occupies a lower-mass regime. Figure \ref{fig:sample} presents a color-magnitude diagram (CMD) comparing the DIVE galaxies (green and magenta circles) with those from CAVITY (orange squares) and \citet{penny2015} (gray contours), demonstrating that our sample extends to significantly lower luminosities and bluer colors. This sample allows us to explore the kinematic and star-forming properties of void galaxies in a new area of parameter space.

We note that although the large-scale structure environments of these galaxies are classified as voids, this does not imply that they are completely isolated on smaller scales. Recent observations from the Dark Energy Spectroscopic Instrument \citep[DESI;][]{dey2019} reveal that several galaxies in our sample have nearby companions. In some cases, the projected separations between our galaxies and their nearest neighbors are as small as $\sim10$s of kiloparsecs. This suggests that local interactions may still play a role even within large under-dense environments. We describe the identification of these companion systems and quantify their properties in Section \ref{subsec:neighbors}. 

% ------- DATA PROPERTY TABLE ------- %
\begin{deluxetable*}{lcccccccc}[h!]
\centering
\tablecolumns{9} 
\tablecaption{General properties of void and field dwarf galaxy sample. \label{tab:data}} 

\tablehead{
\colhead{DIVE-ID$^{\rm{a}}$} & \colhead{NSAv1 ID} & \colhead{RA} & \colhead{DEC} & \colhead{$z^{\rm{b}}$} & \colhead{$R_{p,g}^{\rm{b}}$} & \colhead{$R_{p,g}^{\rm{b}}$} & \colhead{$\log_{10}({M_{\star}})^{\rm{c}}$} & \colhead{$\log_{10}(\rm{SFR})$}\\
\colhead{} & \colhead{} & \colhead{(J2000.0)} & \colhead{(J2000.0)} & \colhead{} & \colhead{(\arcsec)} & \colhead{(kpc)} & \colhead{$[M_{\odot}]$} & \colhead{[$M_{\odot}~\text{yr}^{-1}$]}}
\startdata
\hline
\multicolumn{9}{c}{Void dwarf galaxies$^{\rm{e}}$} \\ 
\hline
1180506$^{\dagger}$    & 317959 & 09:12:51.73 & +31:40:51.48 & 0.0064 & 4.50 & 0.61 & $7.584\pm0.008$ & $-1.548\pm0.007$\\
281238$^{\dagger}$     & 58533 & 09:45:40.99 & +01:37:03.87 & 0.0064 & 5.64 & 0.77 & $7.716\pm0.021$ & $-2.409\pm0.015$\\
1904061$^{\dagger}$    & 437067 & 08:48:43.52 & +22:55:47.60 & 0.0130 & 4.59 & 1.26 & $8.011\pm0.015$ & ---\\
821857$^{\dagger}$     & 196494 & 10:06:42.44 & +51:16:24.23 & 0.0162 & 5.38 & 1.83 & $8.218\pm0.014$ & $-0.942\pm0.008$\\  
1158932$^{\dagger}$    & 245862 & 09:28:44.47 & +35:16:41.14 & 0.0151 & 6.01 & 1.92 & $8.165\pm0.011$ & $-1.012\pm0.008$\\
866934$^{\dagger}$     & 229948 & 09:16:25.07 & +43:00:19.30 & 0.0085 & 8.38 & 1.51 & $8.115\pm0.008$ & $-1.132\pm0.008$\\
825059$^{\dagger}$     & 162785 & 08:13:39.49 & +36:42:34.56 & 0.0130 & 5.98 & 1.62 & $8.579\pm0.008$ & $-1.062\pm0.008$\\
2502521$^{\dagger}$    & 532041 & 09:13:19.89 & +12:32:07.32 & 0.0161 & 4.76 & 1.62 & $8.211\pm0.024$ & $-1.407\pm0.011$\\
1228631$^{\rm{d},\dagger}$    & 269069 & 10:13:58.42 & +39:48:01.62 & 0.0070 & 12.37 & 1.84 & $8.378\pm0.007$ & $-0.942\pm0.007$\\
1876887$^{\dagger}$    & 408617 & 08:49:56.66 & +25:41:02.61 & 0.0080 & 4.54 & 0.77 & $8.178\pm0.007$ & $-1.274\pm0.008$\\
1246626$^{\dagger}$    & 272170 & 11:30:11.93 & +44:27:16.07 & 0.0172 & 7.12 & 2.57 & $8.389\pm0.009$ & $-0.619\pm0.008$\\
1142116$^{\dagger}$    & 316036 & 08:18:19.70 & +24:31:36.94 & 0.0073 & 6.43 & 1.00 & $8.513\pm0.005$ & $-1.406\pm0.013$\\
955106$^{\rm{d},\dagger}$     & 176997 & 10:16:28.21 & +45:19:17.53 & 0.0055 & 7.86 & 0.92 & $8.643\pm0.003$ & $-0.921\pm0.007$\\
1063413$^{\rm{d},\dagger}$    & 295106 & 11:23:22.03 & +45:45:16.34 & 0.0202 & 8.22 & 3.48 & $8.685\pm0.068$ & $-0.892\pm0.012$\\
1074435$^{\dagger}$    & --- & 09:48:00.79 & +09:58:15.43 & 0.0104 & 8.09 & 1.78 & $8.921\pm0.007$ & $-1.895\pm0.091$\\
1280160$^{\dagger}$    & 195112 & 11:07:13.71 & +06:24:42.38 & 0.0085 & 7.38 & 1.33 & $8.729\pm0.005$ & $-0.890\pm0.008$\\
1126100$^{\dagger}$    & 359909 & 09:34:03.03 & +11:00:21.67 & 0.0083 & 4.62 & 0.83 & $9.248\pm0.003$ & $-0.438\pm0.008$\\
\hline
\multicolumn{9}{c}{Field (control) dwarf galaxies} \\ 
\hline
1785212$^{\dagger}$    & 400806 & 07:50:41.62 & +50:57:40.28 & 0.0187 & 4.14 & 1.63 & $8.737\pm0.008$ & $-0.699\pm0.009$\\
1782069$^{\dagger}$    & 404139 & 10:04:38.88 & +67:49:22.05 & 0.0145 & 5.70 & 1.74 & $8.930\pm0.007$ & $-1.229\pm0.014$\\
Pisces A$^{\dagger}$   & --- & 00:14:46.00 & +10:48:47.01 & 0.0008 & 14.27 & 0.24 & $5.949\pm0.027$ & ---\\
Pisces B$^{\dagger}$   & --- & 01:19:11.70 & +11:07:18.22 & 0.0021 & 12.69 & 0.55 & $6.824\pm0.151$ & ---\\
SDSS J0133+1342  & 44349 & 01:33:52.56 & +13:42:09.39 & 0.0087 & 3.10 & 0.57 & $7.429\pm0.015$ & $-1.213\pm0.009$\\
AGC 112504  & 44369 & 01:36:40.92 & +15:05:12.14 & 0.0088 & 6.04 & 1.12 & $8.012\pm0.012$ & $-1.832\pm0.011$\\
UM 240      & 33580 & 00:25:07.43 & +00:18:45.63 & 0.0109 & 6.53 & 1.51 & $8.206\pm0.012$ & $-1.782\pm0.012$\\
SHOC 150    & 40077 & 03:04:57.97 & +00:57:14.09 & 0.0121 & 4.98 & 1.28 & $8.289\pm0.012$ & $-1.504\pm0.010$\\
LEDA 3524$^{\rm{d}}$   & 114264 & 00:58:55.47 & +01:00:17.44 & 0.0179 & 10.91 & 4.10 & $8.639\pm0.010$ & $-0.373\pm0.007$\\
LEDA 101427  & 127830 & 00:24:25.95 & +14:04:10.65 & 0.0142 & 4.95 & 1.49 & $8.947\pm0.005$ & $-0.247\pm0.005$\\
IC 0225$^{\rm{d}}$     & 545417 & 02:26:28.29 & +01:09:37.92 & 0.0051 & 30.10 & 3.30 & $9.117\pm0.003$ & $-1.117\pm0.007$\\
reines65    & 475561 & 11:36:42.72 & +26:43:37.68 & 0.0333 & 8.94 & 6.11 & $9.055\pm0.016$ & $-0.871\pm0.052$\\
[1ex] 
\enddata

\tablecomments{
\tablenotetext{\rm{a}}{ Galaxy ID. For most void galaxies, these are the galaxy index numbers from the KIAS Value Added Galaxy Catalog \citep{choi2010}. For most field galaxies, these are the galaxy names preferred by NASA/IPAC Extragalactic Database (NED). The galaxy ``reines65'' is identified as galaxy 65 from \citet{reines2020}.}
\tablenotetext{\rm{b}}{ Redshifts and $g$-band Petrosian radii are from SDSS DR17 (\citealt{abdurrouf2022}).}
\tablenotetext{\rm{c}}{ Stellar masses are estimated using SDSS $g$ and $r$ band photometry as outlined in Section \ref{subsec:genpop}, following the calibrations from \citet{delosreyes2025}.}
\tablenotetext{\rm{d}}{Galaxies not fully covered by the KCWI FoV. For these galaxies, we instead report the star formation rate values as lower limits.}
\tablenotetext{\dagger}{ Galaxies previously identified as residing in a void by \citet{douglass2018} and adopted as void galaxies in \citetalias{delosreyes2023}.}}
\end{deluxetable*}
% ------- END DATA PROPERTY TABLE ------- %

\begin{figure*}[ht]
    \centering
    \includegraphics[width=1\linewidth]{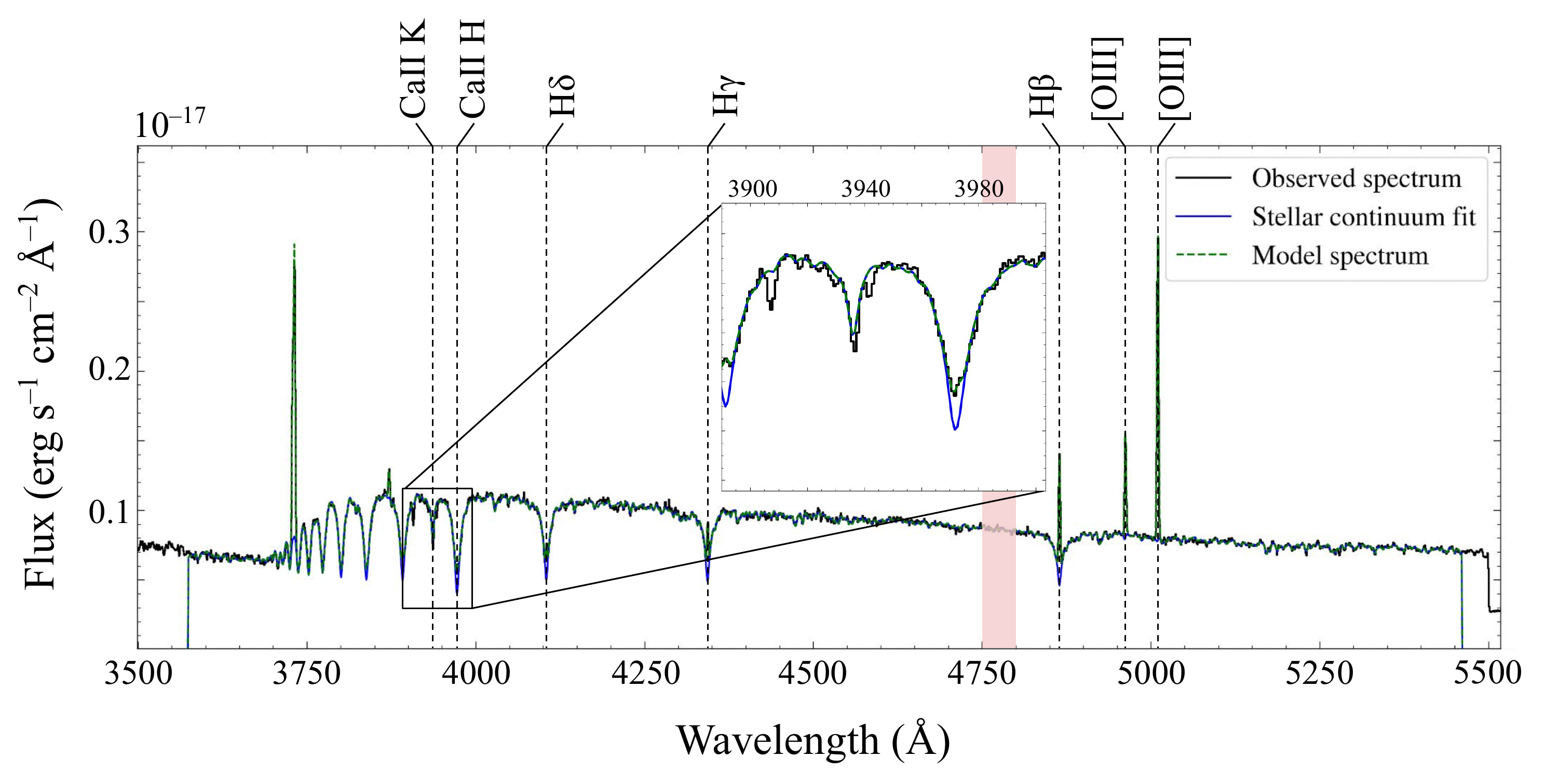}
    \caption{Spectrum of central spatial pixel of DIVE-ID: 1142116 showing the data (black line), stellar continuum model (blue line), and combined stellar continuum and emission line model spectrum (green dashed line). The vertical dashed lines locate some of the absorption/emission features used to trace the stellar/gas kinematics, respectively. The pink region covers the wavelength range in which the stellar continuum S/N is calculated.}
    \label{fig:sample-spec}
\end{figure*}

\subsection{Observations and Data Reduction} \label{subsec:obs}
\citetalias{delosreyes2023} obtained IFU observations using KCWI-Blue on the 10~m Keck II telescope on Mauna Kea (\citealt{morrissey2018}) taken between December 28, 2019 and January 22, 2020. To match the typical angular sizes of the sample galaxies, \citetalias{delosreyes2023} conducted observations using the medium slicer and the blue low-dispersion (BL) grating centered at $\lambda=4500~$\AA, which provides a spectral resolution of $\sim2.4~$\AA\ $(\sigma_{\text{inst}}\sim71~\rm{km~s}^{-1})$ over a wavelength range of $3500-5500$ \AA. The corresponding field of view (FoV) is $20\arcsec\times16\arcsec.5$, translating to physical sizes from $0.87\times0.72$ kpc to $13.7\times11.3$ kpc across the sample redshift range. We find that five galaxies (DIVE-ID: 1228631, DIVE-ID: 955106, DIVE-ID: 1063413, LEDA 3524, and IC 0225) are not fully covered by the KCWI FoV. For these galaxies we report measurements made with KCWI as lower limits. The medium slicer has a spatial sampling of 0\arcsec.70, corresponding to physical sizes of $\sim20-500$ pc. The data were reduced using the IDL-based KCWI pipeline\footnote{\href{https://github.com/Keck-DataReductionPipelines/KcwiDRP}{https://github.com/Keck-DataReductionPipelines/KcwiDRP}} and stacked using the methods from \cite{chen2021}, producing flux-calibrated data cubes aligned and stacked using a drizzling algorithm. Full details of the observations and data reduction are outlined in \citetalias{delosreyes2023}.

\subsection{Ancillary Data} \label{subsec:ancillary}
To complement the limited spectral range of the KCWI data\footnote{Data collected before availability of the red arm on KCWI.} ($3500-5500$ \AA), we make use of integrated spectra from the SDSS Data Release 17 (DR17; \citealt{abdurrouf2022}), which provide full optical coverage ($3800-9200$ \AA) across key emission lines such as \Ha\ and [$\textrm{N}\scriptstyle\mathrm{~II}$]~$\lambda6584$ that fall outside the KCWI blue wavelength range (\citealt{brinchmann2004}; \citealt{tremonti2004}). The 3\arcsec\ SDSS fiber width corresponds to physical scales of 0.1 to 4 kpc across the sample redshift range. The SDSS fiber collects integrated optical spectra in the central region of our targets, which we use to characterize dust attenuation via the Balmer decrement and to measure nebular line ratios that are critical for analyzing ionized gas properties. The SDSS emission line fluxes were accessed directly via the publicly available SDSS Science Archive Server (SAS), obtained from the \texttt{galSpec} value-added catalog from \citet{tremonti2004}, and used in conjunction with our KCWI data to provide a more complete picture of each galaxy's emission properties. We also use integrated photometry (\texttt{modelMag}) from SDSS DR17 using the $g$ and $r$ bands to estimate stellar masses.

\section{Methods} \label{sec:methods}
To measure the stellar and gas kinematics of the DIVE galaxies, this work follows the same general procedure as \citetalias{delosreyes2023}, but with some differences in implementation. \citetalias{delosreyes2023} developed an open-source pipeline to measure stellar kinematics from KCWI IFU data \citep{delosreyes2023software}. In this work, the reduced data cubes are instead analyzed using a modified version of the SDSS-IV Mapping Nearby Galaxies at Apache Point Observatory (MaNGA) Data Analysis Pipeline\footnote{\href{https://github.com/sdss/mangadap/tree/main}{https://github.com/sdss/mangadap/tree/main}} (\dap\ hereafter; \citealt{westfall2019}), adapted for our KCWI data cubes. 

For more details about the \dap, we direct the reader to \citet{westfall2019}. To briefly summarize, the \dap\ extracts both stellar and gas kinematics from a spectrum by performing two separate full-spectrum fits with the penalized pixel-fitting (\ppxf; \citealt{cappellari2004}; \citealt{cappellari2017}) algorithm. In the first fit, the emission lines are masked and only the stellar continuum is fit, yielding the stellar line-of-sight velocity distribution (LOSVD). In the second fit, the stellar kinematics are fixed to the results of the first fit, emission line templates are added, and the weights of the stellar templates are re-optimized along with the emission line fit. Only the gas kinematics are left free to vary, yielding the gas LOSVD. Applying this procedure to each bin or spatial pixel (spaxel) allows us to retrieve spatially resolved measurements to map the stellar and ionized gas kinematics across each galaxy.

Figure~\ref{fig:sample-spec} shows an example spectral fit output by the \dap. The black line represents the observed spectrum, while the blue (solid) and green (dashed) lines correspond to the \ppxf\ fits to the stellar continuum and full model spectrum, respectively. We remove two galaxies (DIVE-ID: 1074435 and SDSS J0133+1342) from our kinematic analysis due to low signal-to-noise (S/N). Finally, we also remove three galaxies (DIVE-ID: 1904061, Pisces A, and Pisces B) from the portions of our analysis involving emission line fluxes, since they were not available in the SDSS SAS (see Table \ref{tab:emline}). 

Below, we summarize the methods used to measure the stellar and warm ionized gas kinematics (Sections~\ref{subsec:vstar} and \ref{subsec:vgas}, respectively) at spatially-resolved and global scales, kinematic position angles and misalignments (Section~\ref{subsec:align}), and other global galaxy properties (Section~\ref{subsec:ancillary}). 

\subsection{Stellar Kinematics} \label{subsec:vstar}
The \dap\ measures stellar kinematics through the first of two full-spectrum fits, while the second fit (described in Section \ref{subsec:vgas}) determines the ionized gas kinematics. During the first fit, strong emission lines are masked to avoid contaminating the stellar continuum model.

We follow a similar approach as \citetalias{delosreyes2023} to measure stellar kinematics. Since the continuum signal-to-noise ratio is often too low to reliably fit, we allow the \dap\ to spatially bin each data cube to increase the continuum S/N. We estimate the S/N in each spaxel by dividing the mean flux by the standard deviation of the flux both measured in the $4750-4800$~\AA\ range. This wavelength range lacks strong emission features and provides a good estimate of the continuum.

This S/N calculation, however, likely underestimates the noise since it does not account for covariance between adjacent spaxels introduced during the stacking process mentioned in Section \ref{subsec:obs}. To account for this, we modify the \dap\ to calculate the covariance correction factor $\eta$ (the ratio of ``true'' noise and the noise assuming no covariance) suggested by \citet{husemann2013}:

\begin{equation} \label{eqn:covarcorr}
    \eta = \frac{\epsilon_{\rm{true}}}{\epsilon_{\rm{no~covar}}}=
    \begin{cases}
        \beta \left( 1 + \alpha \log_{10} N \right) & N \leq N_{\text{thresh}} \\
        \beta \left( 1 + \alpha \log_{10} N_{\text{thresh}} \right) & N > N_{\text{thresh}}
    \end{cases}
\end{equation}
where $N$ is the number of spaxels within each bin, $\alpha$ describes the strength of the dependence of $\eta$ on bin size, $\beta$ is a normalization factor, and $N_{\text{thresh}}$ is a threshold where any additional spaxels are assumed to be sufficiently far apart to not contribute any extra covariance keeping $\eta$ at a constant. We adopt estimates of the covariance parameters $\{\alpha, \beta, N_{\rm{thresh}}\}$ from \citetalias{delosreyes2023}. 

The S/N within each bin is then corrected by multiplying the noise estimate by $\eta$. The \dap\ spatially bins the data using the \texttt{vorbin} Python package (\citealt{cappellari2003}), which creates Voronoi tessellations to spatially bin data to a target S/N. We set a minimum target bin S/N of $\sim10$ for all galaxies; however, galaxies with longer exposures can reach a target S/N as high as 50.
For the galaxies in our sample, the number of spatial bins per galaxy ranges from 5 to 174, with a median of 20 spatial bins per galaxy. 

The \dap\ then attempts to fit each binned spectrum with \ppxf\ using a class of stellar templates defined by the user. The default stellar libraries provided by the \dap\ either fall below the resolution of the KCWI data or do not provide the necessary wavelength coverage to fit the full spectrum. We therefore instead use the high resolution ($R\sim10~000$) X-Shooter Spectral Library (XSL) simple stellar population models (\citealt{chen2014}; \citealt{verro2022}).

After the spectra are fit, the \dap\ returns the stellar velocity and velocity dispersion in each bin as output from 
\ppxf\, which assumes a Gaussian parameterization of the LOSVD. Using the stellar velocities output by the \dap, we compute the flux-weighted average of the velocity to estimate the systemic stellar velocity in each galaxy. We then subtract this systemic velocity from the velocity measured in each bin, removing the bulk motion of stars. We apply corrections to the measured velocity dispersion values output by the \dap, following the procedure outlined in \citet[see their Section 4.1]{law2021} to account for instrumental dispersion and resolution differences between the data and the X-Shooter stellar templates. 

In order to trace whether a galaxy is rotation- or dispersion-dominated, we compute rotation support ($v_{\rm{rot}}/\sigma$) based on global kinematic measurements, where $v_{\rm{rot}}$ is the maximum rotational speed of the galaxy, and $\sigma$ is the intrinsic velocity dispersion. We calculate $v_{\rm{rot}}$ following the approximation from other IFU studies, namely that of \citet{law2009}:

\begin{equation} \label{eqn:vrot}
    v_{\text{rot}} = \frac{1}{2} (v_{\rm{max}} - v_{\rm{min}})
\end{equation}
where $v_{\rm{min}}$ and $ v_{\rm{max}}$ are the medians of the 0th-5th percentile and 95th-100th percentile, respectively. This is done to prevent outliers from dominating the overall velocity field. 

As in \citetalias{delosreyes2023}, we run Monte Carlo simulations with $N=10^4$ iterations, perturbing all bin velocities by their measurement uncertainties. Using a Gaussian kernel density estimator, we smooth the resulting distribution to find its peak as well as the 16th and 84th percentile. We adopt the peak (mode) value as our estimate of $v_{\text{rot}}$ and the 16th and 84th percentile as its uncertainties. We report the values of $v_{\rm{rot},\star}$ for the stellar component in the second column of Table \ref{tab:kinematics}. For the galaxies not fully covered by the KCWI FoV (DIVE-ID: 1228631, DIVE-ID: 955106, DIVE-ID: 1063413, LEDA 3524, and IC 0225), we report $v_{\rm{rot},\star}$ as a lower limit.

To measure the global stellar velocity dispersion, $\sigma_{\star}$, we again follow the overall procedure of \citetalias{delosreyes2023} by computing the flux-weighted average of the velocity dispersions in each bin. However, we update the \citetalias{delosreyes2023} procedure to account for a systematic effect that was overlooked in the previous study: in some spatial bins, extremely shallow absorption features cause \ppxf\ to favor solutions with artificially broadened shallow absorption features, leading to unrealistically high stellar velocity dispersions. We mitigate this effect by imposing a quality criterion based on the strength of the absorption features used in the stellar kinematics fit. Specifically, we require that the Ca~\textsc{II} K line exhibit a minimum depth $\gtrsim20\%$ relative to the local continuum level, corresponding to a limit on the equivalent width of $W_{\rm{CaII~K}} \gtrsim 0.48$ \AA. This ensures only bins with sufficient absorption line depth are used in the analysis.

We then estimate the uncertainty in the global velocity dispersion by propagating the errors in both the binned velocity dispersion and the flux. The adopted values of $\sigma_{\star}$ are shown in the third column of Table \ref{tab:kinematics}. The stellar rotation support $(v_{\rm{rot}}/\sigma)_{\star}$ is then shown in the fourth column of Table \ref{tab:kinematics}. We note that the uncertainties reported here reflect only statistical errors and do not account for systemic uncertainties. A comparison of the results of global stellar kinematics between \citetalias{delosreyes2023} and this work is presented in Appendix \ref{app:comparison}.

% ------- KINEMATICS TABLE ------- %
\begin{deluxetable*}{lcccccc}
\tablecolumns{7} 
\tablecaption{Global kinematic measurements. \label{tab:kinematics}} 

\tablehead{
\colhead{DIVE-ID} & \colhead{$v_{\rm{rot},\star}$} & \colhead{$\sigma_{\star}$} & \colhead{$(v_{\rm{rot}}/\sigma)_{\star}$} & \colhead{$v_{\rm{rot,gas}}$} & \colhead{$\sigma_{\rm{gas}}$} & \colhead{$(v_{\rm{rot}}/\sigma)_{\rm{gas}}$}\\
\colhead{} & \colhead{(km/s)} & \colhead{(km/s)} & \colhead{} & \colhead{(km/s)} & \colhead{(km/s)} & \colhead{}}
\startdata
\hline
\multicolumn{7}{c}{Void dwarf galaxies} \\ 
\hline
1180506 & $31.67^{+3.26}_{-2.25}$ & $40.51 \pm 2.23$ & $0.78^{+0.10}_{-0.07}$ & $15.71^{+0.32}_{-0.19}$ & $30.22 \pm 1.01$ & $0.52^{+0.02}_{-0.02}$ \\
281238 & $31.16^{+2.61}_{-3.13}$ & $43.47 \pm 1.78$ & $0.70^{+0.08}_{-0.06}$ & $29.19^{+1.04}_{-0.71}$ & $27.99 \pm 1.87$ & $1.03^{+0.10}_{-0.06}$ \\
1904061 & $34.66^{+3.77}_{-3.33}$ & $44.16 \pm 1.69$ & $0.77^{+0.10}_{-0.07}$ & $27.12^{+1.00}_{-0.56}$ & $20.11 \pm 0.32$ & $1.35^{+0.05}_{-0.04}$ \\
821857 & $57.60^{+7.38}_{-6.13}$ & --- & --- & $48.88^{+0.36}_{-0.35}$ & $22.88 \pm 0.34$ & $2.13^{+0.04}_{-0.03}$ \\
1158932 & $27.15^{+11.16}_{-1.71}$ & $44.61 \pm 1.83$ & $0.62^{+0.24}_{-0.05}$ & $28.70^{+0.37}_{-0.35}$ & $24.22 \pm 0.47$ & $1.18^{+0.03}_{-0.03}$ \\
866934 & $19.18^{+2.16}_{-1.49}$ & $28.30 \pm 1.67$ & $0.68^{+0.09}_{-0.07}$ & $34.64^{+0.47}_{-0.43}$ & $26.27 \pm 0.81$ & $1.31^{+0.06}_{-0.03}$ \\
825059 & $16.10^{+1.33}_{-1.28}$ & $31.00 \pm 0.58$ & $0.52^{+0.05}_{-0.04}$ & $33.56^{+0.43}_{-0.40}$ & $21.65 \pm 0.51$ & $1.55^{+0.05}_{-0.04}$ \\
2502521 & $21.76^{+3.54}_{-3.36}$ & $35.75 \pm 2.07$ & $0.60^{+0.11}_{-0.10}$ & $24.57^{+0.52}_{-0.71}$ & $20.39 \pm 1.04$ & $1.18^{+0.09}_{-0.05}$ \\
1228631$^{\rm{a}}$ & $31.36^{+2.33}_{-1.99}$ & $41.05 \pm 0.67$ & $0.77^{+0.05}_{-0.05}$ & $45.29^{+0.24}_{-0.23}$ & $21.51 \pm 0.16$ & $2.11^{+0.02}_{-0.02}$ \\
1876887 & $20.52^{+1.51}_{-1.28}$ & $37.83 \pm 0.67$ & $0.54^{+0.04}_{-0.04}$ & $31.41^{+0.37}_{-0.39}$ & $29.02 \pm 0.63$ & $1.08^{+0.03}_{-0.02}$ \\
1246626 & $54.03^{+4.46}_{-3.63}$ & $52.73 \pm 3.11$ & $1.01^{+0.13}_{-0.07}$ & $49.43^{+0.69}_{-0.65}$ & $23.40 \pm 0.43$ & $2.11^{+0.05}_{-0.04}$ \\
1142116 & $15.72^{+0.75}_{-0.59}$ & $26.69 \pm 0.27$ & $0.59^{+0.03}_{-0.02}$ & $36.28^{+0.80}_{-0.52}$ & $17.14 \pm 0.14$ & $2.11^{+0.05}_{-0.03}$ \\
955106$^{\rm{a}}$ & $9.86^{+1.84}_{-0.72}$ & $34.87 \pm 0.35$ & $0.28^{+0.06}_{-0.02}$ & $28.35^{+0.58}_{-0.50}$ & $26.95 \pm 0.06$ & $1.05^{+0.02}_{-0.02}$ \\
1063413$^{\rm{a}}$ & $43.85^{+1.34}_{-1.31}$ & $19.19 \pm 0.78$ & $2.27^{+0.13}_{-0.10}$ & $75.54^{+0.50}_{-0.53}$ & $30.78 \pm 0.79$ & $2.45^{+0.07}_{-0.06}$ \\
1074435 & --- & --- & --- & --- & --- & --- \\
1280160 & $11.37^{+0.97}_{-0.78}$ & $29.51 \pm 0.40$ & $0.39^{+0.03}_{-0.03}$ & $56.04^{+0.67}_{-0.68}$ & $26.15 \pm 0.51$ & $2.14^{+0.05}_{-0.05}$ \\
1126100 & $37.45^{+1.05}_{-0.96}$ & $41.40 \pm 0.23$ & $0.90^{+0.03}_{-0.02}$ & $59.04^{+0.44}_{-0.79}$ & $27.20 \pm 0.09$ & $2.17^{+0.02}_{-0.02}$ \\
\hline
\multicolumn{7}{c}{Field (control) dwarf galaxies} \\ 
\hline
1785212 & $17.14^{+1.84}_{-1.47}$ & $27.13 \pm 1.26$ & $0.63^{+0.08}_{-0.06}$ & $42.52^{+0.48}_{-0.34}$ & $20.76 \pm 0.61$ & $2.04^{+0.08}_{-0.05}$ \\
1782069 & $50.01^{+0.99}_{-1.13}$ & $30.27 \pm 0.48$ & $1.64^{+0.05}_{-0.04}$ & $62.21^{+0.91}_{-0.78}$ & $25.83 \pm 1.41$ & $2.41^{+0.14}_{-0.12}$ \\
Pisces A & $83.63^{+14.11}_{-4.44}$ & --- & --- & $32.34^{+2.65}_{-1.61}$ & $23.82 \pm 0.63$ & $1.36^{+0.12}_{-0.07}$ \\
Pisces B & $57.18^{+7.12}_{-4.47}$ & --- & --- & $29.09^{+0.72}_{-1.06}$ & $39.20 \pm 1.37$ & $0.73^{+0.04}_{-0.03}$ \\
SDSS J0133+1342 & --- & --- & --- & --- & --- & --- \\
AGC 112504 & $20.81^{+2.33}_{-1.66}$ & $34.09 \pm 1.38$ & $0.62^{+0.07}_{-0.06}$ & $25.40^{+0.84}_{-0.48}$ & $25.44 \pm 0.91$ & $1.00^{+0.05}_{-0.04}$ \\
UM 240 & $10.14^{+1.73}_{-1.58}$ & $27.01 \pm 1.21$ & $0.37^{+0.07}_{-0.06}$ & $36.10^{+0.60}_{-0.39}$ & $19.07 \pm 1.22$ & $1.88^{+0.15}_{-0.10}$ \\
SHOC 150 & $13.66^{+1.70}_{-1.42}$ & $17.60 \pm 1.50$ & $0.78^{+0.12}_{-0.10}$ & $25.67^{+0.42}_{-0.11}$ & $34.71 \pm 3.53$ & $0.73^{+0.10}_{-0.05}$ \\
LEDA 3524$^{\rm{a}}$ & $41.73^{+5.46}_{-3.72}$ & $46.13 \pm 2.20$ & $0.89^{+0.15}_{-0.07}$ & $60.97^{+0.42}_{-0.50}$ & $23.81 \pm 0.60$ & $2.57^{+0.06}_{-0.08}$ \\
LEDA 101427 & $17.06^{+1.91}_{-1.03}$ & $31.60 \pm 0.67$ & $0.55^{+0.05}_{-0.05}$ & $17.51^{+0.24}_{-0.25}$ & $12.83 \pm 0.05$ & $1.36^{+0.02}_{-0.02}$ \\
IC 0225$^{\rm{a}}$ & $19.97^{+1.38}_{-0.89}$ & $20.82 \pm 0.35$ & $0.96^{+0.07}_{-0.04}$ & $34.32^{+0.82}_{-0.76}$ & $23.85 \pm 0.04$ & $1.44^{+0.03}_{-0.03}$ \\
reines65 & $67.53^{+5.76}_{-2.44}$ & $41.32 \pm 1.59$ & $1.65^{+0.15}_{-0.09}$ & $79.78^{+0.77}_{-0.65}$ & $34.98 \pm 0.80$ & $2.29^{+0.05}_{-0.06}$ \\
[1ex] 
\enddata
\tablecomments{Reported uncertainties are purely statistical and do not account for systematic uncertainties.
\tablenotetext{\rm{a}}{ Galaxies not fully covered by the KCWI FoV. For these galaxies, we instead report the $v_{\rm{rot}}$ values as lower limits.}}

\end{deluxetable*}
% ------- END KINEMATICS TABLE ------- %

\subsection{Ionized Gas Kinematics} \label{subsec:vgas}
In order to trace the ionized gas component of our galaxies, we focus on regions of recent star formation, which are typically surrounded by ionized hydrogen gas. These H~\textsc{II} regions are zones of warm photoionized gas ($T\sim10^4$ K) produced from ultraviolet (UV) radiation from young, massive stars usually emitting strong nebular lines.

To measure the warm ionized gas kinematics, the \dap\ models the spectrum in each spaxel using a combination of stellar templates (which contain no emission lines) and emission line templates. To remain consistent with the approach taken for the stellar kinematics, we adopt the XSL templates to model the stellar continuum. The emission lines themselves are modeled as single Gaussian profiles, with the velocities of all fitted lines tied to a common value while the velocity dispersions are fit independently for each line (\citealt{belfiore2019}; \citealt{westfall2019}). Our sample of galaxies generally exhibits strong emission line features (median \Hb\ S/N$\sim9$), due in part to the selection criteria mentioned in Section \ref{subsec:sample}. Therefore, unlike with the stellar kinematics, we do not perform any spatial binning to increase the S/N. Instead, we extract LOSVD measurements in each spaxel with a minimum \Hb\ S/N of 5 (chosen to ensure reliable kinematic measurements).

Given the wavelength range of our observations ($3500-5500$~\AA), we focus on \Hb\ as our primary tracer of warm ionized gas, since it directly traces hydrogen recombination following ionization from ongoing star formation. However, we note that the \dap\ also fits several other emission lines within the KCWI blue spectral range. Among these, the \oiii~$\lambda5007$ line is typically the strongest (typical S/N$\sim15$) in our sample. We extract kinematic measurements from the \oiii~$\lambda5007$ fits, but find no significant differences compared to the \Hb-derived measurements presented in Section \ref{sec:results}. 

Global ionized gas kinematics are derived from the velocity and dispersion maps produced by the \dap\ using the emission line fits. We apply the same methodology described in Section \ref{subsec:vstar} to determine the systemic gas velocity in each galaxy by computing the flux-weighted average of the spaxel velocities. We then subtract this value from the gas velocity measured in each spaxel to remove the galaxy's bulk motion of gas. We apply the same corrections from \citet[see their Section 4.1]{law2021} for instrumental dispersion and resolution mismatches to the measured gas velocity dispersions.

To quantify the maximum rotation speed of the gas $v_{\rm{rot}}$ in each galaxy, we again use Equation \ref{eqn:vrot}, generate $N=10^4$ Monte Carlo realizations of the gas velocity maps, and smooth the resulting distributions with a Gaussian kernel density estimator. As before, we adopt the peak as our best estimate of $v_{\rm{rot}}$, with the 16th and 84th percentiles as uncertainties. The values of $v_{\rm{rot},~gas}$ for our entire sample are reported in the fifth column of Table \ref{tab:kinematics}. For galaxies DIVE-ID: 1228631, DIVE-ID: 955106, DIVE-ID: 1063413, LEDA 3524, and IC 0225, we report $v_{\rm{rot},~gas}$ as a lower limit.

We then compute the global gas velocity dispersion, $\sigma_{\rm{gas}}$, by taking a flux-weighted average of the dispersions from each spaxel, propagating both flux and dispersion uncertainties to estimate the associated error. The values of $\sigma_{\rm{gas}}$ for each galaxy are listed in the sixth column of Table \ref{tab:kinematics}. Finally, we show the ratio $(v_{\rm{rot}}/\sigma)_{\rm{gas}}$ in the seventh column of Table \ref{tab:kinematics}. As with the stellar kinematics, the uncertainties reported for the gas kinematic measurements only reflect statistical errors and do not account for systematic uncertainties.

\subsection{Stellar-Gas Alignments} \label{subsec:align}
\begin{figure}[t!]
    \centering
    \includegraphics[width=1\linewidth]{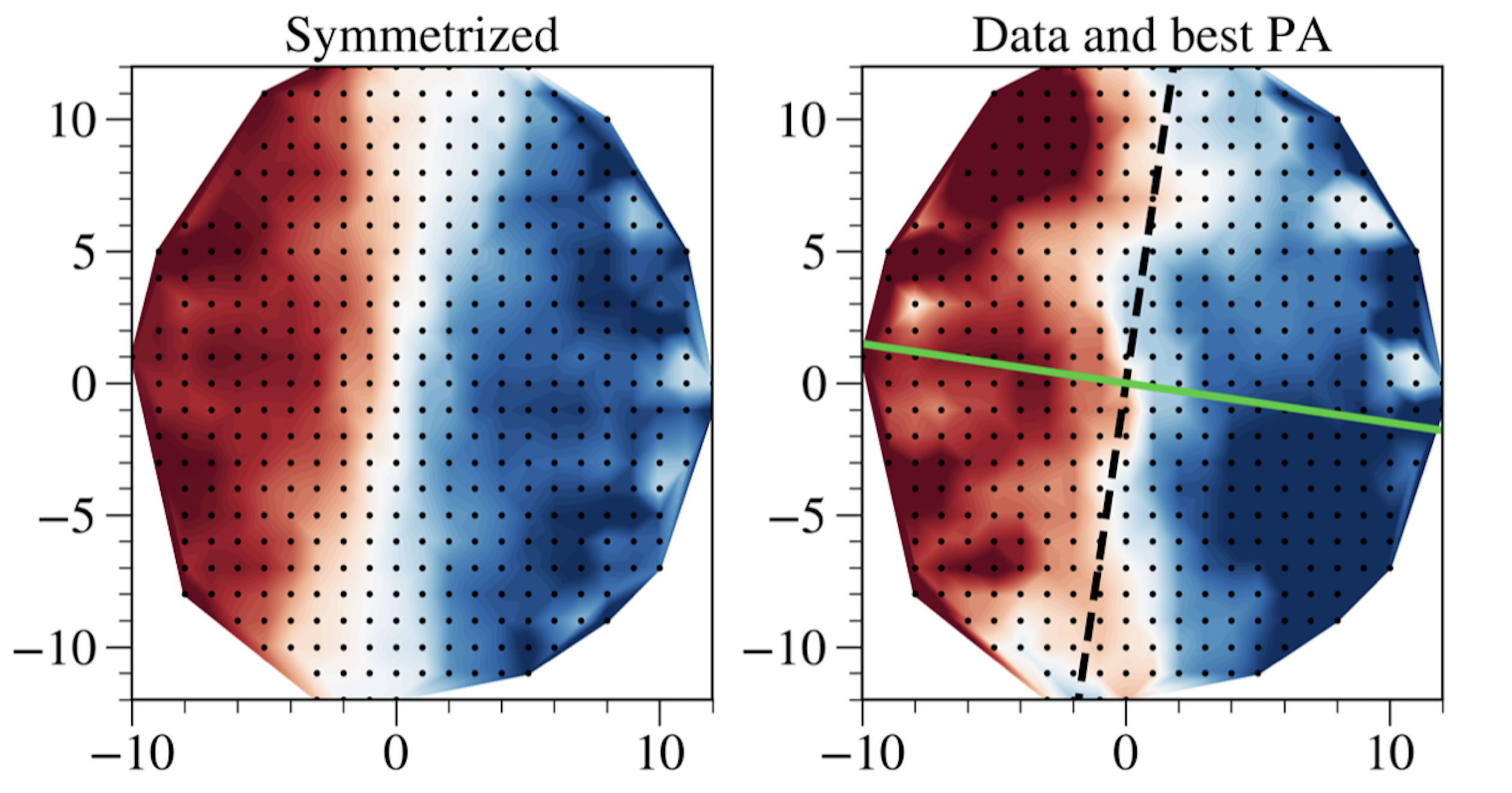}
    \caption{Example output from \texttt{PaFit} for the \Hb\ velocity field of DIVE-ID: 281238. Left: Symmetrized velocity field from which the position angle is calculated. Right: Input velocity field data with best fit position angle (green line) and rotation axis (black dashed line).}
    \label{fig:pafit}
\end{figure}

In order to quantify the directional misalignments between the gas and stellar velocity fields, we measure the position angle offset between the two fields. The global kinematic position angle for each component is found using the Python-based \texttt{PaFit} package based on the \texttt{Kinemetry} algorithm (Appendix C of \citealt{krajnovic2006}). This package assumes that a rotating galaxy will produce an axisymmetric velocity field about its kinematic major axis (i.e., redshifted and blueshifted sides mirrored across the axis), then searches for the position angle (PA) that minimizes $\chi^2$ and best aligns with the expected symmetry. We then estimate the uncertainty in the PA by calculating where the change in $\chi^2$ corresponds to a 1$\sigma$ confidence interval. Figure \ref{fig:pafit} shows an example \texttt{PaFit} output for DIVE-ID: 281238, with the symmetrized \Hb\ velocity field on the left, and the data and best position angle fit (shown in green) on the right. In some cases, \texttt{PaFit} does not return a reliable position angle fit even when rotation is present in the velocity field. For these systems, we estimate the position angle by eye, flag the measurement, and adopt an uncertainty of $\pm10^{\circ}$, following the work of \citet{bryant2019}. 

\begin{figure*}[ht]
    \centering
    \includegraphics[width=1\textwidth]{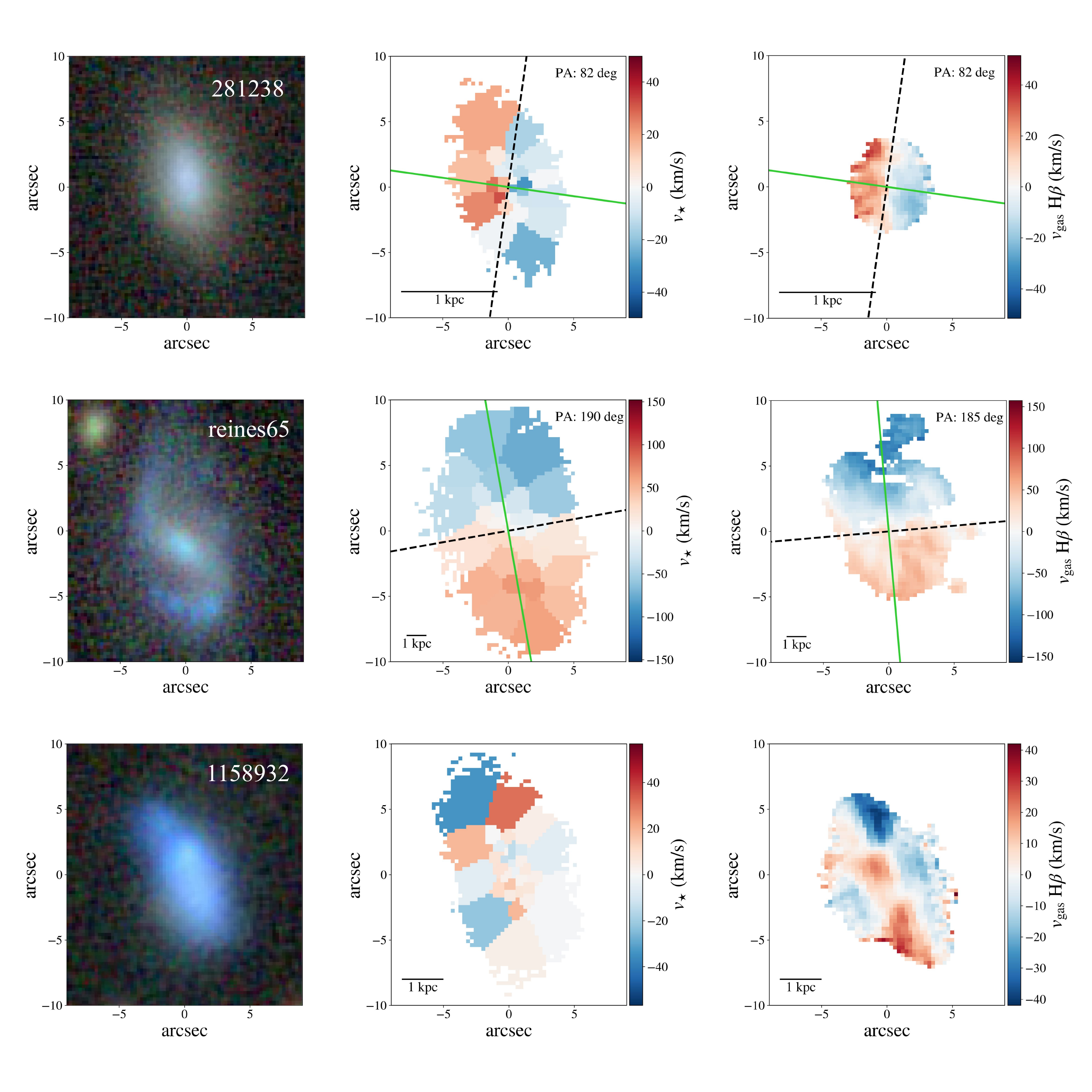}
    \caption{Examples of stellar and gas velocity fields with different position angle classifications. Each row corresponds to one galaxy. \emph{Left column}: DESI Legacy Survey \citep{dey2019} $grz$ images. \emph{Middle column}: Stellar velocity field maps with their estimated position angles (green solid lines) and rotation axes (black dashed lines). \emph{Right column}: \Hb~velocity field maps with their estimated position angles (green solid lines) and rotation axes (black dashed lines). \emph{Top row}: galaxy with a robust position angle fit (``good''). \emph{Middle row}: galaxy where \texttt{PaFit} failed to return a reliable position angle despite visible rotation; the stellar and gas position angles were estimated by eye (``eye''). \emph{Bottom row}: galaxy with no clear rotation in either kinematic component (classified as ``nr,'' for ``no rotation'').}
    \label{fig:gas-stellar-maps}
\end{figure*}

For each galaxy, we define the position-angle offset $\Delta\rm{PA}$ as the absolute difference (in degrees) between the stellar and ionized gas kinematic position angles:

\begin{equation} \label{eqn:pa}
    \Delta\rm{PA} \equiv |\rm{PA}_{\rm{gas}} -\rm{PA}_{\star}|.
\end{equation}
We note that not all velocity fields show coherent rotation, which can lead to ambiguous and erroneous position angles; these galaxies are flagged and are not used in calculating trends involving $\Delta\rm{PA}$. The resulting stellar and gas PAs and $\Delta\rm{PAs}$ are listed in Table \ref{tab:pangles}. Table~\ref{tab:pangles} also lists flags for each kinematic component indicating how its PA was determined: a reliable \texttt{PaFit} fit (``good''), an estimate by eye when \texttt{PaFit} fails to converge (``eye''), or not measurable when no coherent rotation is visually present in that component (``nr''). Figure \ref{fig:gas-stellar-maps} provides representative examples for each case. Each row corresponds to a single galaxy: the left panel shows the white-light image, the middle panel the stellar velocity map with its estimated PA, and the right panel the ionized gas velocity map with its PA. The top row illustrates a galaxy with a robust PA fit (flagged as ``good'' in Table~\ref{tab:pangles}). The middle row shows a case where \texttt{PaFit} did not return reliable position angles for the stellar or gas components despite visible rotation and were instead estimated by eye (``eye''). Finally, the bottom row demonstrates a galaxy with no clear rotation in either kinematic component (``nr'').

Galaxies flagged as ``nr'' in Table \ref{tab:pangles} are excluded from any analysis involving $\Delta$PA, as described above. However, we still include their $v_{\rm{rot}}$ and ($v_{\rm{rot}}/\sigma$) measurements in Table \ref{tab:kinematics}, where these values instead trace the velocity distribution spread across the galaxy rather than ordered rotation. 

% ------- POSITION ANGLE TABLE ------- %
\begin{deluxetable*}{lccccccc}
\tablecolumns{6} 
\tablecaption{Position angle measurements. \label{tab:pangles}} 

\tablehead{
\colhead{DIVE-ID} & \colhead{Stellar PA} & \colhead{(PA flag)$^{\rm{a}}_{\star}$} & \colhead{Gas PA} & \colhead{(PA flag)$^{\rm{a}}_{\rm{gas}}$} & \colhead{PA Offset}\\
\colhead{} & \colhead{(deg)} & \colhead{} & \colhead{(deg)} & \colhead{} & \colhead{(deg)}}
\startdata
\hline
\multicolumn{6}{c}{Void dwarf galaxies} \\ 
\hline
1180506 & --- & nr & $99 \pm 4$ & good & ---\\
281238 & $82 \pm 17$ & good & $82 \pm 6$ & good & $0\pm18$\\
1904061 & --- & nr & --- & nr & ---\\
821857 & --- & nr & $127 \pm 1$ & good & ---\\  
1158932 & --- & nr & --- & nr & ---\\
866934& $190 \pm 10$ & eye & $185 \pm 10$ & eye & $5 \pm 14$\\
825059 & $125 \pm 21$ & good & $130 \pm 10$ & eye & $5 \pm 23$\\
2502521 & $96 \pm 31$ & good & $79 \pm 2$ & good & $17 \pm 31$\\
1228631 & $133 \pm 9$ & good & $156 \pm 2$ & good & $23 \pm 9$\\
1876887 & --- & nr & $135 \pm 1$ & good & ---\\
1246626 & $190 \pm 10$ & eye & $165 \pm 10$ & eye & $25 \pm 14$\\
1142116 & $131 \pm 15$ & good & $355 \pm 10$ & eye & $136 \pm 18$\\
955106 & $143 \pm 16$ & good & --- & nr & ---\\
1063413 & $190 \pm 10$ & eye & $195 \pm 10$ & eye & $5 \pm 14$\\
1074435 & --- & --- & --- & --- & ---\\
1280160 & --- & nr & $58 \pm 2$ & good & ---\\
1126100 & $167 \pm 10$ & good & $159 \pm 3$ & good & $8 \pm 10$\\
\hline
\multicolumn{6}{c}{Field (control) dwarf galaxies} \\ 
\hline
1785212 & $135 \pm 37$ & good & $100 \pm 5$ & good & $35 \pm 37$\\
1782069 & $29 \pm 4$ & good & $41 \pm 2$ & good & $12 \pm 4$\\
Pisces A & $300 \pm 10$ & eye & --- & nr & ---\\
Pisces B & --- & nr & --- & nr & ---\\
SDSS J0133+1342 & --- & --- & --- & --- & ---\\
AGC 112504 & --- & nr & --- & nr & ---\\
UM 240 & $95 \pm 24$ & good & --- & nr & ---\\
SHOC 150 & $67 \pm 23$ & good & $82 \pm 1$ & good & $15 \pm 23$\\
LEDA 3524 & $39 \pm 14$ & good & $35 \pm 10$ & eye & $4 \pm 17$\\
LEDA 101427 & --- & nr & --- & nr & ---\\
IC 0225 & $26 \pm 5$ & good & --- & nr & ---\\
reines65 & $190 \pm 10$ & eye & $185 \pm 10$ & eye & $5 \pm 14$\\
[1ex] 
\enddata

\tablecomments{ 
\tablenotetext{\rm{a}}{The PA flag indicates the reliability or method of the fit: good = good fit; nr = no clear rotation; eye = position angle estimated by eye.}
} 
\end{deluxetable*}
% ------- END POSITION ANGLE TABLE ------- %

\subsection{Integrated Galaxy Properties} \label{subsec:genpop}
In addition to measuring the kinematics of the galaxies in our sample, we use ancillary photometric and spectroscopic data to characterize the global properties of each galaxy, such as stellar masses, dust attenuation, star formation rates (SFRs), and nebular line diagnostics. 

We use the empirical stellar mass calibration for low-mass galaxies from \citet{delosreyes2025}, which uses $k$-corrected SDSS $g$ and $r$ band magnitudes:

\begin{figure*}[ht!]
    \centering
    \includegraphics[width=1\textwidth]{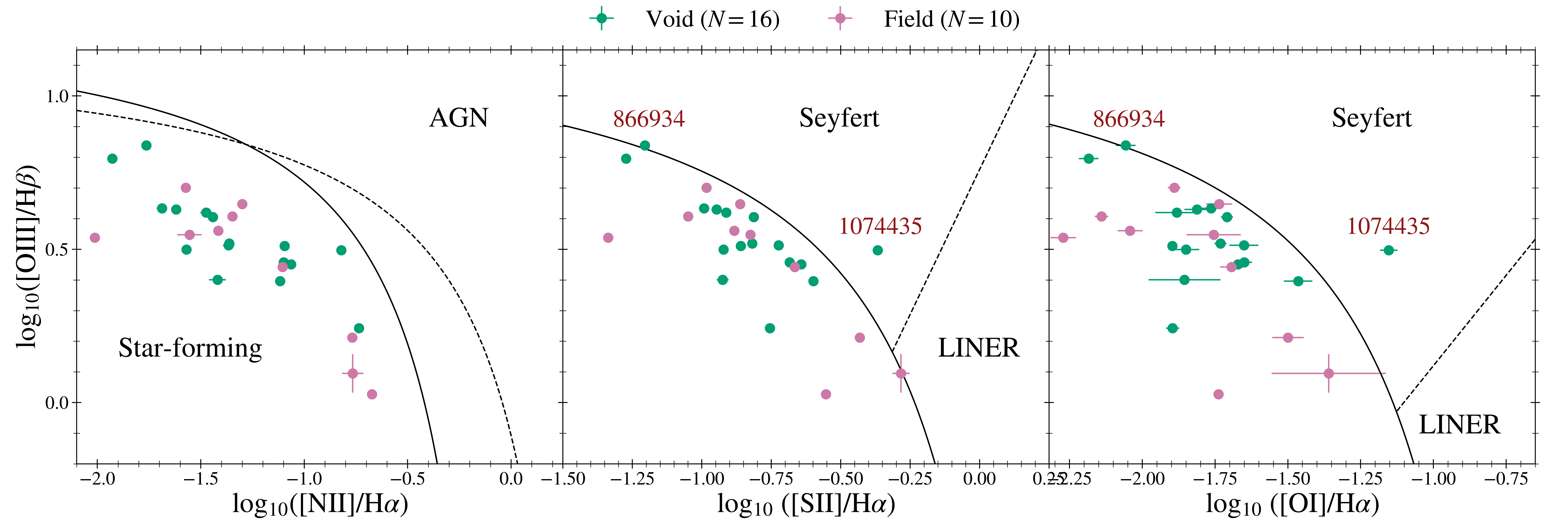}
     \caption{BPT diagrams of the DIVE sample for which SDSS spectra were available. Green points depict the void galaxy sample. Magenta points depict the field galaxy control sample. Star-forming and AGN classifications shown in solid and dotted black lines are from \citet{kauffmann2003} and \citet{kewley2006}. Two galaxies (DIVE-ID: 866934 and DIVE-ID: 1074435) populate the SF region of the \oiii$\lambda5007$/\Hb\ versus \nii$\lambda6583$/\Ha\ diagram (left), but they appear in the AGN region of the \oiii$\lambda5007$/\Hb\ versus \sii$\lambda\lambda6717,6731$/\Ha\ diagram (middle) and the \oiii$\lambda5007$/\Hb\ versus \oi$\lambda6300$/\Ha\ diagram (right).}
     \label{fig:bpt}
\end{figure*}

\begin{equation} \label{eqn:mass}
    \begin{aligned}
    &\log_{10}(M_{\star}/M_{\odot})=\\
    &\begin{cases}
        1.986 + 1.315(g-r) - 0.365M_{g}\text{, }~M_g>-18.5\\
        1.598 + 1.347(g-r) - 0.4M_g\text{, }~M_g\leq-18.5
    \end{cases}
    \end{aligned}
\end{equation}
where $g-r$ is the rest-frame color and $M_g$ is the absolute magnitude in the SDSS $g$ band. The stellar mass estimates and their corresponding uncertainties are found in the eighth column of Table \ref{tab:data}.

The wavelength range of the ancillary SDSS spectra introduced in Section \ref{subsec:ancillary} provides coverage of key emission lines that are mostly missed by our KCWI observations. We derive emission line properties including the Balmer decrement, SFR, and nebular line ratio diagnostics using the following optical lines: \Hb, \oiii~$\lambda$5007, [$\textrm{O}\scriptstyle\mathrm{~I}$]~$\lambda$6300, \Ha, [$\textrm{N}\scriptstyle\mathrm{~II}$]~$\lambda$6584, and [$\textrm{S}\scriptstyle\mathrm{~II}$]~$\lambda\lambda$6717,6731. 

We correct the SDSS emission line fluxes following the empirical relations found in \citet{calzetti1994} and \citet{calzetti2000}. The SDSS emission line fluxes from the SAS are corrected for Milky Way (MW) foreground obscuration \citep{tremonti2004}. The intrinsic, dust-corrected fluxes $F_{\text{corr}}$, are derived using

\begin{equation} \label{eqn:obsflux}
    F_{\text{corr}}(\lambda) = F_{\text{obs}}(\lambda)~10^{0.4k(\lambda)E(B-V)}
\end{equation}
where $F_{\text{obs}}$ are the observed fluxes, $k(\lambda)$ is the reddening curve from \citet{calzetti2000}, and $E(B-V)$ is the color excess, which is calculated using the Balmer decrement from \citet{momcheva2013}:

\begin{equation} \label{eqn:ebv}
    E(B-V) = 1.97\log_{10}\left[\frac{(\text{H}\alpha/\text{H}\beta)_{\text{obs}}}{(\text{H}\alpha/\text{H}\beta)_{\text{intr}}} \right]
\end{equation}
assuming $(\text{H}\alpha/\text{H}\beta)_{\text{intr}} = 2.86$ \citep{osterbrock1989}. The SDSS extinction-corrected flux values and their corresponding uncertainties for our sample are listed in Appendix \ref{app:emline}. We emphasize, however, that these measurements are based on 3\arcsec\ SDSS fiber spectra and therefore probe only the central regions of each galaxy.

To estimate total SFRs, we begin by integrating the KCWI IFU spectra of each galaxy since spatial coverage of the KCWI data better captures the full extent of our galaxies than the SDSS fiber. We correct the integrated spectra for foreground Galactic extinction due to the MW by applying Equation \ref{eqn:obsflux} and using the $E(B-V)$ color excess measurements from \citet{schlafly2011}. The integrated spectra are then corrected for each galaxy's intrinsic dust content using Equation \ref{eqn:obsflux} and Equation \ref{eqn:ebv} assuming the dust distribution is uniform across the galaxy. We then measure the \Hb~flux in each integrated spectrum using the spectral line analysis tool, \texttt{LiMe}\footnote{\href{https://lime-stable.readthedocs.io/en/latest/}{https://lime-stable.readthedocs.io/en/latest/}} \citep{fernandez2024}. The integrated \Ha~flux is then recovered following the assumption that $(\text{H}\alpha/\text{H}\beta)_{\text{intr}} = 2.86$. 

We then calculate SFRs using the calibration introduced by \citet{kennicutt1998} and later updated in \citet[see their Table 1 and Equation 12]{kennicutt2012} based on the \Ha\ recombination line:
\begin{equation} \label{eqn:sfr}
    \log_{10}\text{SFR}~[M_{\odot}~\text{yr}^{-1}] = \log_{10} L_{\text{H}\alpha} - \log_{10} C_{\text{H}\alpha}
\end{equation}
where $L_{\rm{H}\alpha}$ is the \Ha~luminosity in units of $\rm{ergs}~\rm{s}^{-1}$, and $\log_{10} C_{\rm{H}\alpha} = 41.27$. The estimated values of SFR and their associated uncertainties for each galaxy are listed in the ninth column of Table \ref{tab:data}. Since the KCWI FoV does not cover the full extent of DIVE-ID: 1228631, DIVE-ID: 955106, DIVE-ID: 1063413, LEDA 3524, and IC 0225, we report the SFRs of these galaxies as lower limits.

Emission lines can also indicate which energy source is responsible for the observed emission. Using dust-corrected emission line fluxes from SDSS, we construct Baldwin-Phillips-Terlevich (BPT) diagrams \citep{baldwin1981} to determine the dominant ionization mechanism in each galaxy and place them in one of the following classifications: star-forming, active galactic nuclei (AGN), or composite (\citealt{kewley2001}; \citealt{kauffmann2003}; \citealt{kewley2006}). Figure \ref{fig:bpt} shows where DIVE galaxies lie on three different diagrams that plot \oiii$\lambda5007$/\Hb\ as a function of \nii$\lambda6583$/\Ha~(left), \sii$\lambda\lambda6717,6731$/\Ha~(middle), and \oi$\lambda6300$/\Ha\ (right). The \sii\ and \oi\ BPT diagrams were motivated by \citet{polimera2022}, who find the \nii\ BPT diagram to be metallicity-sensitive; the other two diagrams are optimized for ``typical'', low-metallicity dwarf galaxies with AGN. 

Based on SDSS spectra, all galaxies but two (DIVE-ID: 866934 and DIVE-ID: 1074435) from the parent DIVE sample lie well within the star-forming regions of the BPT diagrams; we provide further discussion of these two systems in Section \ref{subsec:individual}.

\subsection{Nearest neighbors} \label{subsec:neighbors}
Although the galaxies in our void sample reside within large-scale cosmic voids, they are not necessarily isolated on smaller, local scales. To investigate their local environments, we visually inspect the region surrounding each galaxy using the DESI Legacy Surveys sky viewer\footnote{\href{https://www.legacysurvey.org/}{https://www.legacysurvey.org/}}, searching for potentially associated companion galaxies within a radius of $1.5^{\circ}$ that have DESI-measured redshifts similar to those of the DIVE galaxy sample within $z\sim\pm0.005$. Because the DESI survey did not specifically target low-$z$ dwarf galaxies \citep[the low-redshift DESI catalog is largely driven by the DESI LOW-$Z$ Secondary Target Survey, Bright Galaxy Survey, and Emission Line Galaxy sample;][]{Darragh-Ford2023,hahn2023,raichoor2023}, the resulting companion catalog is likely incomplete, particularly in the low mass regime. However, this preliminary companion search provides initial constraints on the local environments of the DIVE galaxy sample.

We find that 8 out of 16 void galaxies and 3 out of 11 field galaxies have at least one nearby companion within an angular distance of $1.5^{\circ}$ and velocity separation of $\lesssim200~\rm{km~s}^{-1}$, corresponding to projected separations ranging from $9-780$ kpc. To quantify the relative gravitational influence of these nearby companions, we calculate the dimensionless tidal interaction strength parameter, $Q_{\rm{tide}}$, introduced by \citet{dahari1984} and later refined by \citet{argudo-fernandez2015}:

\begin{equation} \label{eqn:qtide}
    Q_{\text{tide}} \equiv \sum_{i} \frac{M_i}{M_t} \left(\frac{D_t}{d_i} \right)^3
\end{equation}
where $M_t$ and $M_i$ is the stellar mass of the target galaxy and the $i$-th companion galaxy, respectively. The distance between the target galaxy and $i$-th companion galaxy is denoted by $d_i$, and $D_t$ is an estimate of the diameter of the target galaxy. We calculate $Q_{\text{tide}}$ using both projected and redshift-estimated, physical distances (see Section \ref{subsec:implications}).

\section{Results} \label{sec:results}
We investigate the global kinematic properties of the stellar and warm ionized gas components in our sample of void and field galaxies. We focus on two key diagnostics: the level of rotation support ($v_{\rm{rot}}/\sigma$) and the position angle misalignment between the stellar and gas components ($\Delta\rm{PA}$). These quantities provide insight into how galaxies gain and redistribute angular momentum, as well as how internal and external processes influence their kinematics.

\begin{figure}[ht!]
    \centering
    \includegraphics[width=1\linewidth]{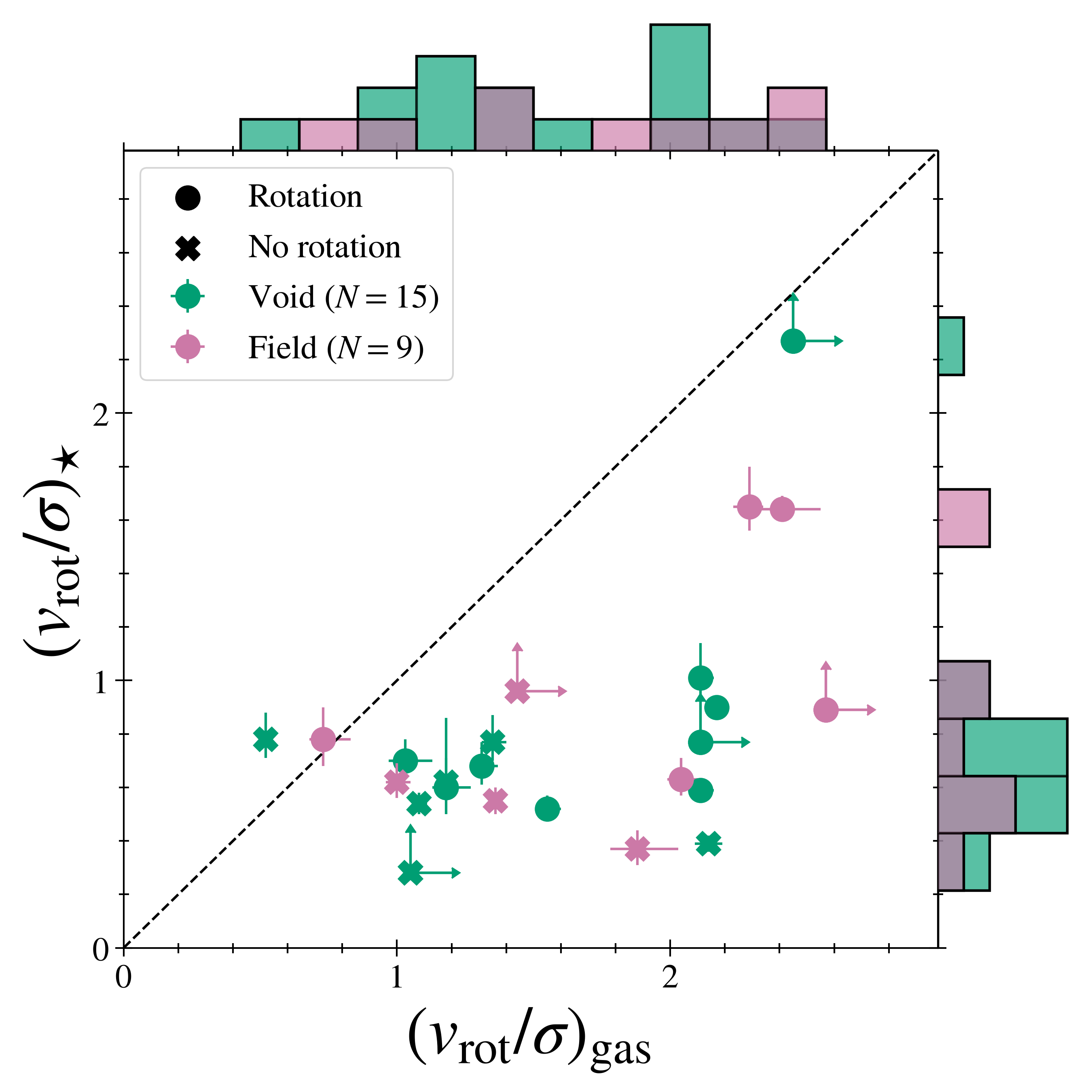}
    \caption{$(v_{\rm{rot}}/\sigma)$ for the stellar (vertical axis) and warm ionized gas components (horizontal axis). The black dotted line is a one-to-one line. The void galaxy sample is shown in green points, while the field galaxies are shown in magenta. Circle points represent galaxies with ordered rotation. Crosses represent the galaxies with no clear rotation; for these galaxies, we use $v_{\rm{rot}}$ as a tracer of the velocity distribution spread instead of ordered rotation as mentioned in Section \ref{subsec:align}. Marginal distributions show number of rotating and non-rotating galaxies in each $(v_{\rm{rot}}/\sigma)$ bin.}
    \label{fig:vsigmas}
\end{figure}

\subsection{Stellar and Gas Kinematics} \label{subsec:gas-stellar_kinematics}
The ratio ($v_{\rm{rot}}/\sigma$) characterizes the balance between ordered rotation and random motion, where higher values ($v_{\rm{rot}}/\sigma \gg 1$) indicate rotation-supported (``disky'') systems, and lower values ($v_{\rm{rot}}/\sigma \lesssim 1$) suggest dispersion-dominated (``puffy'') systems. Values of stellar and warm ionized gas ($v_{\rm{rot}}/\sigma$) are found in the fourth and seventh columns of Table \ref{tab:kinematics}, respectively. Comparing ($v_{\rm{rot}}/\sigma$) for the gas and stellar components allows us to test whether the two components are dynamically coupled. Figure \ref{fig:vsigmas} shows a comparison of ($v_{\rm{rot}}/\sigma$) for the stellar (vertical axis) and warm ionized gas (horizontal axis) kinematic components for the void (green) and field (magenta) samples. 

The stellar component generally has lower ($v_{\rm{rot}}/\sigma$) values, falling within a range of $0\lesssim (v_{\rm{rot}}/\sigma)_{\star} \lesssim2$, suggesting more dispersion-supported kinematics. We compute mean values of stellar rotation support of $\langle v_{\rm{rot}}/\sigma\rangle_{\star} = 0.76\pm0.44$ for the void sample and $\langle v_{\rm{rot}}/\sigma\rangle_{\star} = 0.90\pm0.43$ for the field sample (where the uncertainties reflect the standard deviation of the sample distribution). For the full sample, we calculate a mean value of stellar rotation support of $\langle v_{\rm{rot}}/\sigma\rangle_{\star}=0.91\pm0.52$. In contrast, the gas component exhibits higher rotational support with values ranging from $0.5\lesssim (v_{\rm{rot}}/\sigma)_{\rm{gas}} \lesssim2.5$, indicating more disk-like kinematics. We compute average values of gas rotation support of $\langle v_{\rm{rot}}/\sigma\rangle_{\rm{gas}} = 1.56\pm0.56$ for the void sample, $\langle v_{\rm{rot}}/\sigma\rangle_{\rm{gas}} = 1.75\pm0.61$ for the field sample, and $\langle v_{\rm{rot}}/\sigma\rangle_{\rm{gas}}=1.60\pm0.69$ for the full sample. For both the stellar and gas components, the mean $v_{\rm{rot}}/\sigma$ values are consistent between the void and control field samples within their associated uncertainties.

\subsection{Misalignments vs. Galaxy Properties} \label{subsec:offset}
The offset between stellar and gas rotation, $\Delta$PA, is often interpreted as an indicator of external influences such as mergers, tidal interactions, or cold gas accretion in massive galaxies (e.g., \citealt{davis2011}; \citealt{bryant2019}). However, the role of these mechanisms in low-mass galaxies remains largely unexplored.

\begin{figure}[t!]
    \centering
    \includegraphics[width=0.8\columnwidth]{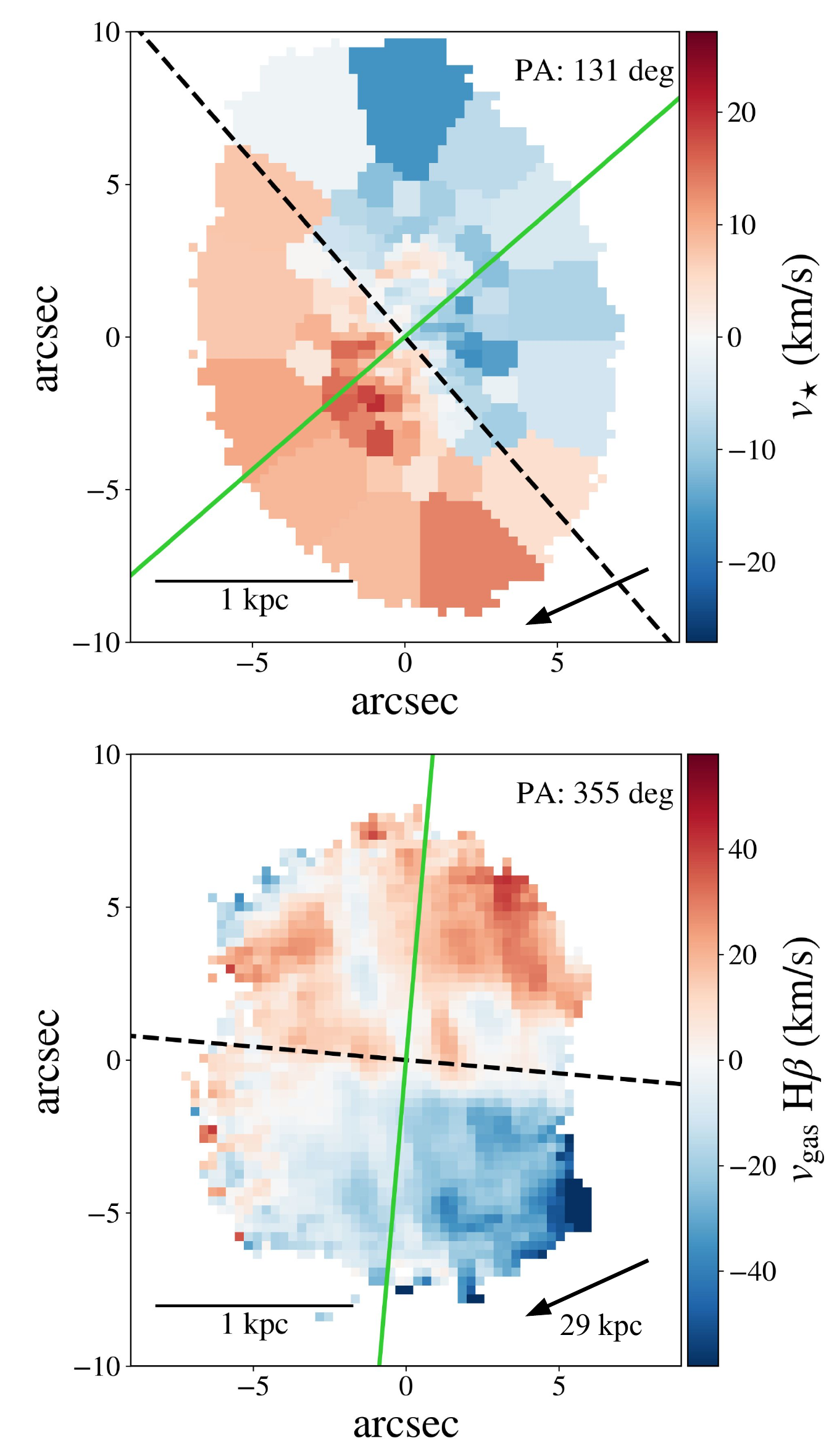}
    \caption{Stellar (top) and \Hb\ gas (bottom) velocity maps of misaligned galaxy DIVE-ID: 1142116. The black dashed line represents the axis of rotation of the galaxy, and the green line shows the measured position angle (PA). The black arrow points in the direction of the nearest neighbor with projected distance (shown only in the \Hb\ gas velocity map) given in kiloparsecs.}
    \label{fig:misalign}
\end{figure}

When classifying misalignments between the two kinematic components, we adopt the scheme used by \citet{bryant2019}: systems are considered \emph{aligned} when $0^{\circ}\leq\Delta\rm{PA}<40^{\circ}$, \emph{misaligned} when $40^{\circ}\leq\Delta\rm{PA}<140^{\circ}$, and \emph{counter-rotating} when $140^{\circ}\leq\Delta\rm{PA}\leq180^{\circ}$. We identify one void galaxy (DIVE-ID: 1142116) with a clear misalignment between the stellar and warm ionized gas velocity fields ($\Delta\rm{PA}\sim 136^{\circ}$). Figure \ref{fig:misalign} shows the stellar (top) and warm ionized gas (bottom) velocity maps and their respective PA measurements of this misaligned galaxy. No other strong misalignments are found in our sample, although one void galaxy (DIVE-ID:2502521) and one field galaxy (DIVE-ID: 1785212) have $1\sigma$ error bars extending into the misaligned region. 

\begin{figure*}[ht]
    \centering
     {\includegraphics[width=\textwidth]{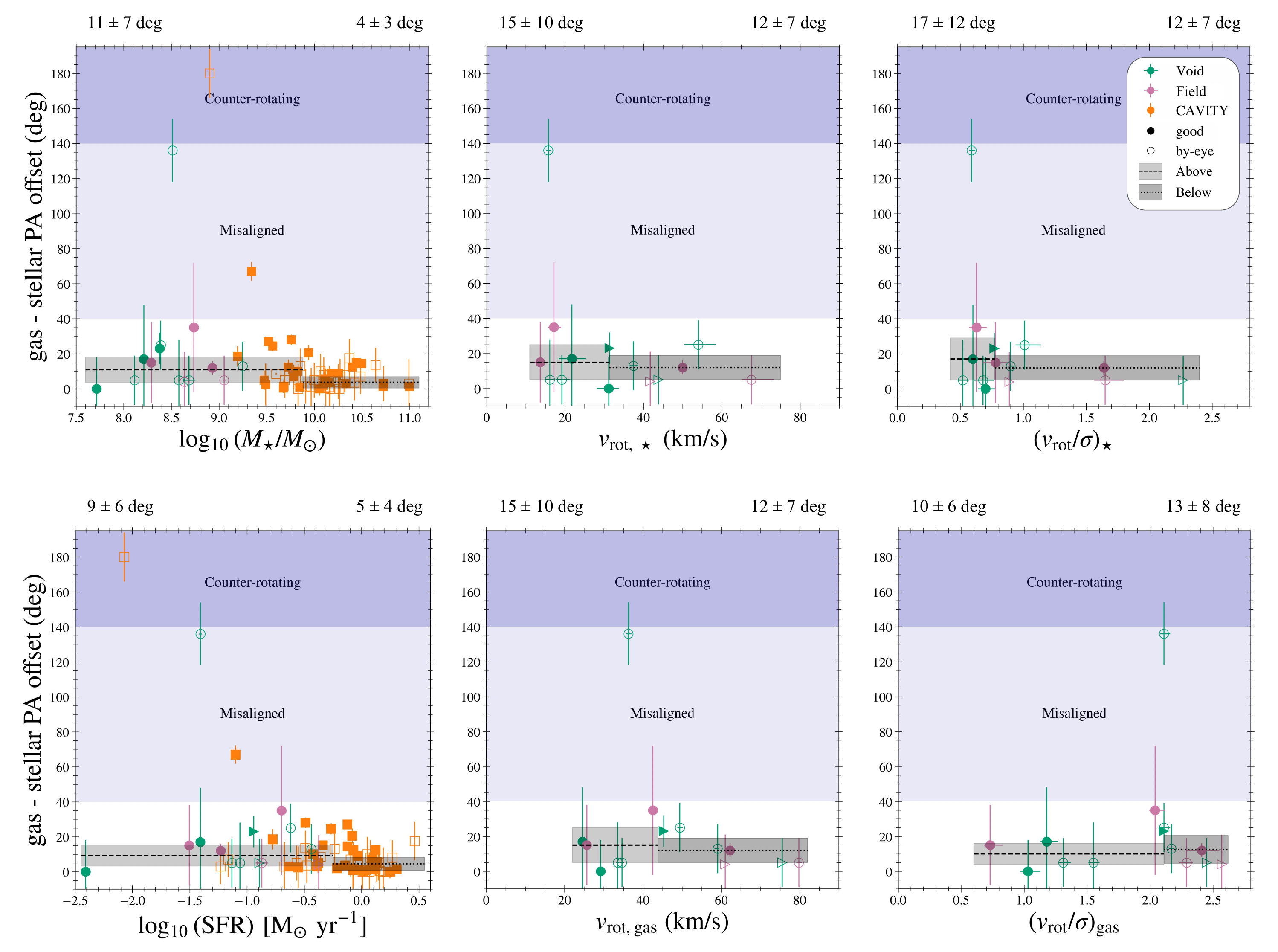}}
    \caption{Gas-stellar position angle offset, $\Delta$PA, as a function of galaxy properties. Green points show the DIVE void sample while the magenta points represent the field galaxy control sample. Orange data points represent the CAVITY DR1 sample for comparison. Open circles show the galaxies in which the position angle estimation was performed ``by-eye'' as mentioned in Section \ref{subsec:gas-stellar_kinematics}. Light and dark purple regions show the misaligned and counter-rotating regions of $\Delta$PA, respectively. Each panel is a comparison to a different galaxy property. \emph{Top left}: stellar mass. \emph{Bottom left}: SFR. \emph{Top middle}: $v_{\rm{rot,}\star}$. \emph{Bottom middle}: $v_{\rm{rot,gas}}$. \emph{Top right}: $(v_{\rm{rot}}/\sigma)_{\star}$. \emph{Bottom right}: $(v_{\rm{rot}}/\sigma)_{\rm{gas}}$. The sample is divided into two equal halves about the median of each galaxy property. The dashed and dotted lines show the median $\Delta$PA for the below- and above-median halves, respectively, and the gray shaded regions indicating the corresponding MAD. The median and MAD values for each half are reported in the upper left (below-median) and upper right (above-median).}
    \label{fig:paoffset_global}
\end{figure*}

We wish to find whether any trends exist between the position angle offset ($\Delta$PA) and the galaxy properties measured in this study. We find that 7 of 16 void galaxies and 6 of 11 field galaxies do not show signs of rotation in either one or both kinematic components according to their velocity maps (i.e., are flagged ``nr'' in Table~\ref{tab:pangles}), and are thus excluded from the following analysis. For the remaining $N=14$ galaxies which have clear rotation in both the stellar and gas components, we show $\Delta$PA as a function of several galaxy properties in Figure \ref{fig:paoffset_global}. We show the void sample in green and the field sample in magenta, though we note that our sample sizes are too small to statistically compare the two. Open circles denote the galaxies for which one or both components had position angle estimations done by-eye (see PA flags in Table \ref{tab:pangles}). 

The top left panel of Figure \ref{fig:paoffset_global} shows $\Delta$PA as a function of stellar mass. Here, we compare our results to data from the CAVITY survey of void dwarf galaxies (\citealt{garcia-benito2024}; orange points), which cover a higher mass range than our sample. We measure position angles for the stellar and ionized gas (traced by the \Ha\ emission line) components for $N=99$ CAVITY DR1 galaxies using the same methods outlined in Section \ref{subsec:align}. The bottom left panel shows $\Delta$PA as a function of SFR, as measured from the integrated KCWI spectra for our sample (see Section \ref{subsec:genpop}) and the \Ha\ line for the CAVITY sample \citep{garcia-benito2024}. The middle column of Figure \ref{fig:paoffset_global} shows the $\Delta$PA as a function of $v_{\rm{rot}}$ for the stellar (top middle) and the warm ionized gas (bottom middle) components. The rightmost columns show the position angle offset versus $(v_{\rm{rot}}/\sigma)_\star$ (top right) and $(v_{\rm{rot}}/\sigma)_{\rm{gas}}$ (bottom right). 

Qualitatively, we find that galaxies with larger PA offsets tend to have lower stellar masses, SFRs, $v_{\rm{rot},\star}$, and $(v_{\rm{rot}}/\sigma)_{\star}$. We measure this quantitatively for each galaxy property by dividing the full sample (including void, field, and CAVITY galaxies where applicable) into the 0-50th percentile and 50th-100th percentile of the respective galaxy property, and computing the median and median absolute deviation (MAD) of $\Delta$PA in each half. The median values are shown as dashed and dotted lines in Figure \ref{fig:paoffset_global} for the below- and above-median halves, respectively, with the light and dark gray shaded regions indicating the corresponding MAD. The median and MAD values for the below- and above-median halves are also reported at the top left and top right of each panel. We find that the scatter in $\Delta$PA for the stellar mass, SFR, and $(v_{\rm{rot}}/\sigma)_{\rm{gas}}$ does not significantly change between the below- and above-median bins. For $v_{\rm{rot},\star}$, $v_{\rm{rot,gas}}$, and $(v_{\rm{rot}}/\sigma)_{\star}$, the scatter in $\Delta$PA is higher in the below-median bins than the above-median bins; however, given the small sample size, we cannot conclusively report a trend based on these statistics.

\begin{figure}[ht]
    \centering
     {\includegraphics[width=0.85\columnwidth]{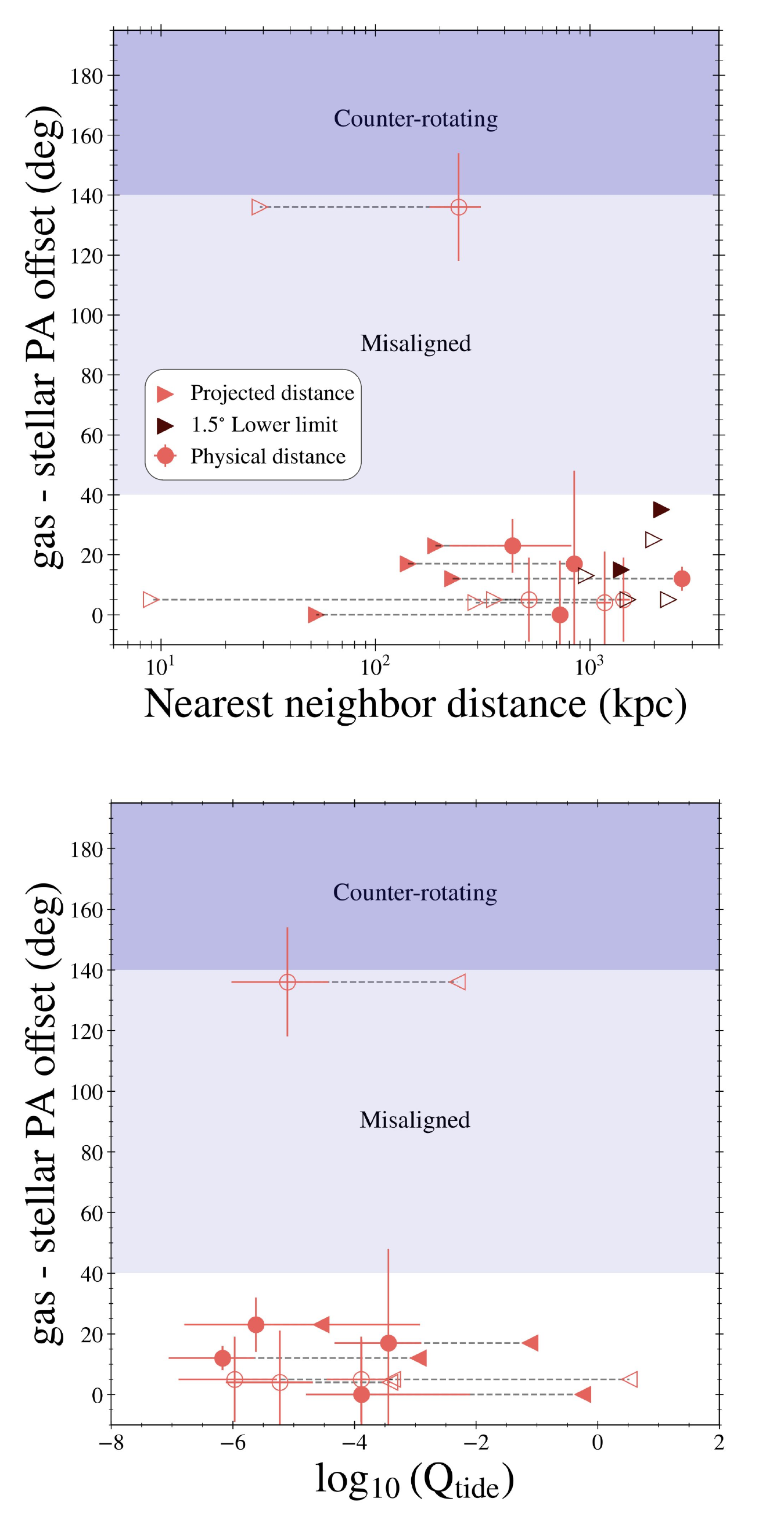}}
    \caption{Similar to Figure \ref{fig:paoffset_global}: $\Delta$PA as a function of (top) nearest-neighbor distance and (bottom) dimensionless tidal interaction strength parameter, $Q_{\rm{tide}}$, for galaxies with nearby companions. Open points represent galaxies that had the PA in one or both kinematic components estimated ``by-eye.'' Pink circles show quantities measured using 3-D physical separations, while pink triangles represent quantities measured using projected distances. Since projected separations are lower limits on the true 3-D separations, the triangle markers denote lower limits on nearest-neighbor distance in the top panel and upper limits on $Q_{\rm{tide}}$ in the bottom panel. Dashed lines connect the projected separation estimate to the corresponding redshift-derived measurements. Maroon triangles denote lower limits on the nearest-neighbor distance for galaxies with no obvious companions within 1.5$^{\circ}$. Qualitatively, the most misaligned system in our sample is also the system with the shortest physical distance (and among the shortest projected distance) to a companion. However, this is not the case for $Q_{\rm{tide}}$ where the most misaligned system does not show the strongest interaction strength.}
    \label{fig:paoffset_comp}
\end{figure}

As described in Section \ref{subsec:neighbors}, eight void and three field galaxies show evidence of having nearby neighbors. Of these 11 galaxies with companions, three exhibit little or no rotation in one or both components, while eight show clear rotation in both stellar and warm ionized gas. Figure \ref{fig:paoffset_comp} shows the $\Delta\rm{PA}$ for the eight galaxies with clear rotation and nearby companions, as a function of nearest neighbor distance (top panel) and tidal strength parameter, $Q_{\rm{tide}}$ (bottom panel), similar to Figure \ref{fig:paoffset_global}. Open points represent galaxies which had position angle estimations performed ``by-eye.'' Pink circles represent quantities measured using 3-D physical distances derived from redshift separations, assuming the velocity difference between each pair is dominated by the Hubble flow; pink triangles represent quantities measured using projected distances (which are conservative lower limits on the true distances). We note that peculiar velocities, which we do not correct for, introduce an additional uncertainty in the 3-D separations. Maroon triangles in the top panel indicate lower limits on nearest neighbor distance for the $N=6$ galaxies that show clear rotation in both kinematic components, but that do not appear to have any neighbors within angular separations of 1.5$^{\circ}$. 

\section{Discussion} \label{sec:disc}
The stellar and warm ionized gas kinematics presented in this work reveal a diverse range of dynamical behavior among low-mass dwarf galaxies, including systems with evidence of kinematic misalignments. The physical origin of these features remains uncertain, particularly for dwarf galaxies residing in under-dense environments. In this section, we examine notable individual systems, discuss the physical interpretation of the observed kinematic misalignments and LOSVD, and summarize the uncertainties and limitations affecting our interpretations.

\subsection{Comments on Individual Systems} \label{subsec:individual}
While the majority of galaxies in our sample exhibit relatively regular kinematic behavior, a subset show distinct or unusual features that warrant individual discussion. Here we briefly comment on these systems, which highlight the diversity of low-mass dwarf galaxies. 

\begin{figure*}[ht!]
    \centering
     {\includegraphics[width=\textwidth]{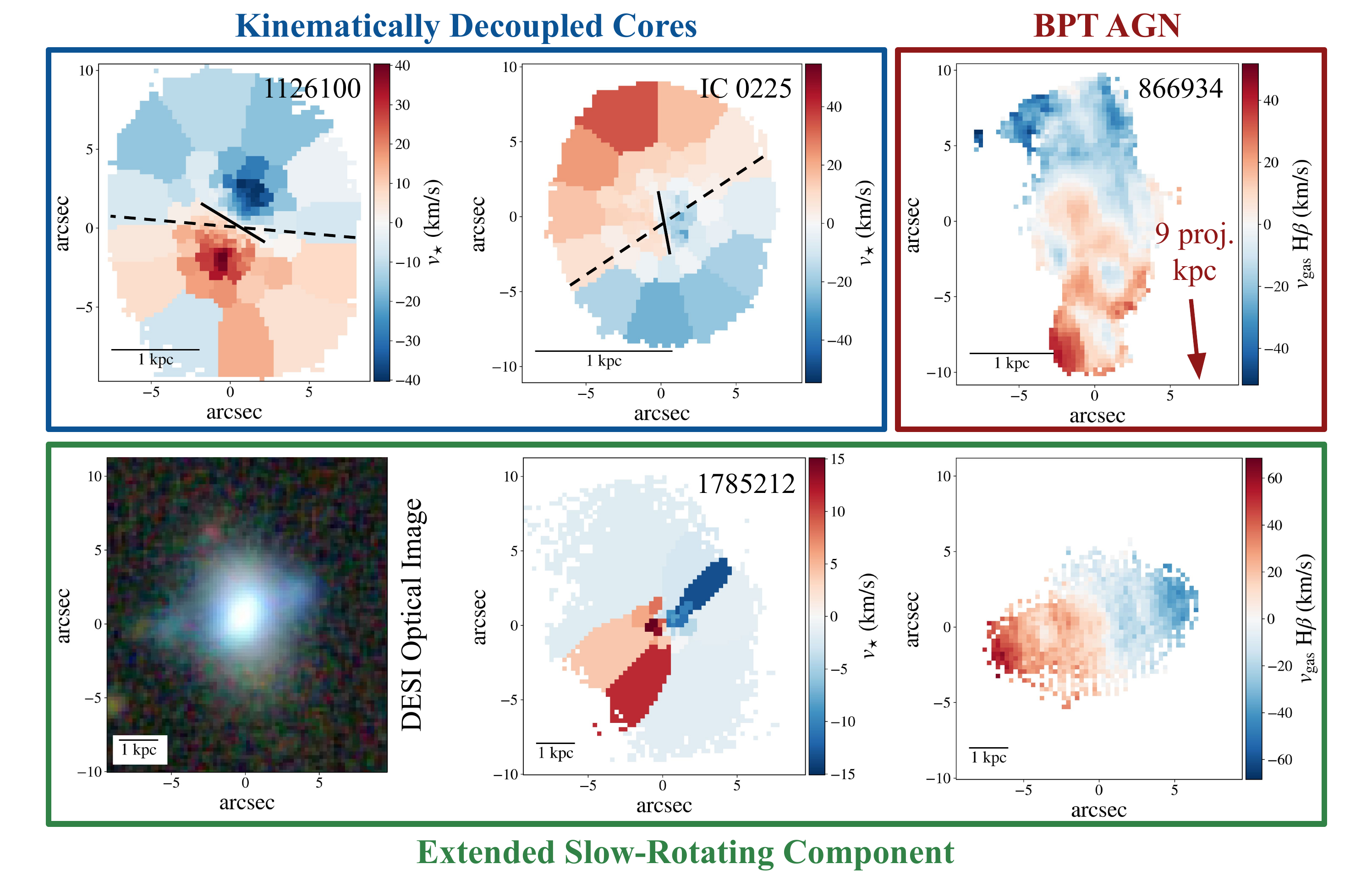}}
    \caption{Individual systems of interest, grouped according to their features. \emph{Top left} (blue box): Stellar velocity maps of galaxies DIVE-ID: 1126100 and IC 0225, which exhibit kinematically decoupled cores. The black solid lines represent the axis of rotation for the central (core) component, and the black dashed lines represent the axis of rotation for the rest of the galaxy body. \emph{Top right} (red box): \Hb\ velocity map of BPT AGN candidate DIVE-ID: 866934. The arrow points in the direction of the nearest projected neighbor at a projected distance of $\sim9$ kpc. \emph{Bottom} (green box): DESI optical image (left), stellar velocity map (center), and \Hb\ velocity map (right) of galaxy DIVE-ID: 1785212. This galaxy shows a slow-rotating component visible in the optical image and stellar velocity map.}
    \label{fig:individuals}
\end{figure*}

\emph{Kinematically-decoupled cores:} Dwarf galaxies DIVE-ID: 1126100 and IC 0225 show evidence for a possible kinematically-decoupled core (KDC) in the stellar component, where the central region exhibits a different line-of-sight velocity structure than the outer galaxy. The top left panels in Figure \ref{fig:individuals} (outlined in blue) show the stellar velocity maps of these two galaxies; the black solid lines denote the axis of rotation for the central (core) component while the black dashed lines represent the axis of rotation for the rest of the galaxy. DIVE-ID: 1126100 shows a slight change in stellar axis of rotation between the central core and the galaxy body by $\sim26^{\circ}$; the warm ionized gas axis of rotation is aligned with the stellar axis of rotation of the main galaxy body. IC 0225 shows a more prominent decoupling in the stellar axis of rotation between the central core and the galaxy body by $\sim66^{\circ}$, while the warm ionized gas velocity map shows no evidence for rotation. 

KDCs are usually found in early-type elliptical galaxies with preference to more massive systems, and they are mostly formed through mergers or interactions \citep[see][and references therein]{ebrova2021}. However, these galaxies do not show any evidence of nearby neighbors within the $1.5^{\circ}$ search radius. \citet{diaz2016} posit that the misalignment between the central core and outer body axes of rotation can be explained by a warped disk viewed face-on. If this is correct, the warp itself may be a relic of a previous interaction with a system that has since departed the $1.5^{\circ}$ radius or the result of misaligned gas accretion from the cosmic web \citep{sancisi2008}. Low surface-brightness tidal features (e.g., stellar streams, tidal tails, etc.) are not detectable in our data or DESI optical imaging and would require deeper imaging.

\emph{AGN candidates:} Several galaxies in our sample have been identified as potential AGN candidates in previous works. Galaxies DIVE-ID: 1074435, DIVE-ID: 1228631, and DIVE-ID: 1063413 were selected as AGN candidates based on Wide-field Infrared Survey Explorer (WISE) infrared colors (\citealt{asmus2020}), and DIVE-ID: 1074435 was also classified as an AGN candidate through analysis of the $\textrm{He}\scriptstyle\mathrm{~II}$ $\lambda4686$ line and BPT diagrams \citep[see Figure \ref{fig:bpt};][]{moran2014, sartori2015,manzano-king2020}. However, DIVE-ID: 1074435 is excluded from our kinematic analysis due to poor data quality, likely caused by foreground stellar contamination along the line-of-sight. For the remaining galaxies (DIVE-ID: 1228631 and DIVE-ID: 1063413), we examine the KCWI data for signatures of AGN activity, such as broad emission components or wings, but find no evidence for these features in either the KCWI spatially resolved or the SDSS integrated spectra. 

DIVE-ID: 866934 has not, to our knowledge, been previously identified as an AGN candidate, but it lies near the AGN region of the metallicity-insensitive BPT diagrams (middle and right panels of Figure \ref{fig:bpt}) based on its SDSS central 3\arcsec\ spectrum. Given that its error bars overlap with the \citet{kewley2006} boundary \citep[and that these boundary lines themselves carry uncertainties around $\sim0.1$ dex, which further complicates the BPT classification;][]{kewley2001}, we consider this a marginal AGN candidate. However, the stellar and warm ionized gas velocity maps show no obvious signatures of AGN-driven kinematic disturbance. Both components show clear, well-ordered rotation with a small $\Delta\rm{PA}$ of $\sim5^{\circ}$. The \Hb\ velocity map is shown in the top right corner of Figure \ref{fig:individuals} (outlined in red). This galaxy appears to be a satellite to a more massive companion within 30\arcsec\ (projected distance of $\sim 9$ kpc); the red arrow points in the direction of the companion. While we observe two small regions ($\sim1-2$\arcsec\ across) of blue-shifted emission embedded within the red-shifted side of the galaxy in the \Hb\ velocity map toward the direction of the host, the spectra in these regions do not show broad emission lines or wings typically associated with AGN activity. If AGN activity is present but weak at optical wavelengths, X-ray or radio observations could confirm or rule out the low-luminosity AGN in this system. The line ratios may also reflect hard ionizing radiation from young, massive stars or Wolf-Rayet (WR) stars, which are known to produce AGN-like ratios in dwarf galaxies \citep{brinchmann2008,levesque2010}, though we find no spectral signatures (e.g., WR bump, high-ionization emission lines, etc.) of these in either the SDSS integrated or KCWI IFU spectra.

\emph{Extended slow-rotating component:} Finally, one galaxy (DIVE-ID: 1785212) shows a stellar component that appears to extend beyond the rotating disk. As shown in the bottom row of Figure \ref{fig:individuals} (outlined in green), this galaxy shows clear stellar and warm ionized gas rotation within an inclined disk-like structure. However, the stellar velocity map (bottom middle) shows an additional slow-rotating component with a consistent near-zero line-of-sight stellar velocity ($\sim-2~\rm{km~s}^{-1}$) surrounding the rotating component. This slow-rotating component is also visible as an extended structure in optical images (bottom left) and appears in the central region of the gas velocity map (bottom right).

The physical nature of this extended structure is unclear. The near-zero line-of-sight velocity and extended morphology are broadly consistent with a low surface-brightness stellar halo, which are usually built up through mergers or accretion \citep[e.g.,][]{cooper2010,merritt2016}. This component could also represent a bulge-like component with low line-of-sight velocity but high velocity dispersion \citep{kormendy1982}; however, our data do not have sufficient S/N to fully capture the stellar or gas velocity dispersions across the entire galaxy. On the other hand, the observed structure could be due to a polar ring/disk system in which a second component orbits nearly perpendicular to the main disk and appears face-on in projection \citep{whitmore1990,moiseev2011}. We also note that the apparent disk in the stellar velocity field could be an artifact of the Voronoi binning, where faint outer spaxels are assigned to large bins dominated by brighter spaxels near the center, extending the apparent structure of the disk. Higher resolution imaging and deeper spectroscopy are needed to help disentangle these scenarios.

\subsection{Physical Implications} \label{subsec:implications}
Kinematic misalignments between the stellar and warm ionized gas components imply that processes capable of redistributing angular momentum are present in at least some dwarf galaxies. In low-mass systems, due to their shallow gravitational potential wells, both internal processes and external mechanisms may perturb the gas velocity field relative to the stars. 

Internal mechanisms, such as feedback from stars or from AGN, may contribute to the observed kinematic misalignments. Stellar feedback is thought to play an important role in dwarf galaxies, particularly in dwarf galaxies with shallow gravitational potential wells where supernova-driven turbulence and outflows can more easily perturb the interstellar medium \citep{dekel1986,maclow1999,governato2010}. If stellar feedback contributes significantly to the observed misalignments, one might expect galaxies with kinematic misalignments to show higher SFRs at fixed mass, which is not clearly seen in the bottom left panel of Figure \ref{fig:paoffset_global}. 

Recent studies have also begun identifying higher fractions of AGN in dwarf galaxies \citep{reines2013,mezcua2024,pucha2025}, though the effect of AGN feedback in the low-mass regime is largely unexplored. Neither of the two misaligned galaxies (DIVE-ID: 1142116 and DIVE-ID: 2502521) show AGN signatures on the BPT diagram (Figure \ref{fig:bpt}), suggesting that feedback from a central black hole is unlikely to be the dominant mechanism.

External processes such as minor mergers, tidal interactions, or accretion of cold gas may also introduce angular momentum to the gas that is decoupled from the pre-existing stellar component. Interestingly, the two void galaxies identified as kinematically misaligned (DIVE-ID: 1142116 and DIVE-ID: 2502521) both have at least one nearby companion. The direction to the nearest projected neighbor is shown by the black arrow in Figure \ref{fig:misalign}. DIVE-ID: 1142116 (with a $\Delta\text{PA} \sim 136^{\circ}$) has one companion at a projected separation of $\sim30$ kpc ($Q_{\rm{tide}}\sim8.0\times10^{-6}$), making it one of the closest companion systems in our sample in both projected and physical distance. Assuming a virial radius of $\sim50-100$ kpc for the galaxies in these mass ranges, the virial radii likely overlap, suggesting possible interaction. DIVE-ID: 2502521 has two companions at projected separations of $\sim140$ kpc and $\sim260$ kpc ($Q_{\rm{tide}}\sim3.6\times10^{-4}$), whose separations exceed the virial radius estimates and are therefore unlikely to be interacting. DESI optical images do not reveal any faint merger signatures (e.g., merger shells, tidal tails, etc.) in either DIVE-ID: 1142116 or DIVE-ID: 2502521; however, deeper imaging could reveal these low surface-brightness features if present. A follow-up program is currently underway to collect 1.4 GHz Karl G. Jansky Very Large Array (VLA) observations (including these systems) to search for faint H\,{\sc i} companions or gas accretion.

This suggests that local environment, rather than large-scale void classification, may play an important role in shaping the kinematic properties of dwarf galaxies. While galaxies residing in voids are typically associated with isolation \citep[e.g.,][]{kreckel2012}, the presence of nearby companions indicates that galaxy interactions can still occur and may influence the kinematic structure on local scales \citep{bidaran2025}. We note that our void classifications are based on the catalog by \citet{pan2012}, which traces voids using galaxies with $M_r<-20.09$ from SDSS; low-mass dwarf companions below this luminosity threshold may therefore go undetected.

The mass regime studied in this work has mostly gone unexplored with other similar works focusing on galaxies with higher stellar masses \citep[e.g.,][]{pandya2017,bryant2019}. Our detection of misaligned systems in the low-mass regime complements the findings of \citet{bryant2019}, who reported only three galaxies with strong stellar-gas misalignments below $M_{\star} < 10^9~M_{\odot}$ in a sample of 1213 galaxies from the Sydney-AAO Multi-object Integral field spectrograph \citep[SAMI;][]{croom2012} Galaxy Survey \citep[][]{bryant2015}. The small fraction of low-mass galaxies with misalignments could suggest that processes that produce stellar-gas misalignments in high-mass galaxies may differ from those in low-mass galaxies. However, we do note that a considerable fraction of low-mass galaxies have sufficiently low S/N in the stellar component such that no PA can be measured; future observations could target larger, statistically complete samples to better understand the mechanisms driving misalignment in low-mass galaxies.

Beyond the kinematically misaligned systems, the global kinematic properties of our sample do not show any clear trends related to the presence of nearby companions. Galaxies with the highest stellar velocity dispersions do not necessarily have obvious nearby companions within projected separations of $\sim200$ kpc. Furthermore, the galaxies identified as kinematically misaligned do not show unusually large velocity dispersions. This suggests that processes driving high stellar velocity dispersions and stellar-gas misalignments may not be directly connected, and could arise through different physical mechanisms. We also find that 48\% of galaxies in our sample do not show clear signs of rotation in either one or both kinematic components, suggesting a large fraction of these systems are dynamically hot. 

A comparison of stellar-gas kinematics of the DIVE sample with predictions from simulations is presented in \citet{ruan2026}. Using the Marvelous Massive Dwarfs simulation suite, they find that $v_{\rm{rot}}/\sigma$ increases with galaxy mass and that the gas kinematic component is systematically more rotation-supported than the stellar kinematic component across the dwarf mass range, consistent with our findings in this work. We note, however, that \citet{ruan2026} measure gas kinematics from \Hi, whereas we measure the gas kinematics from the warm ionized gas. Figure 4 from \citet{ruan2026} shows the stellar $v_{\rm{rot}}$, $\sigma$, and $v_{\rm{rot}}/\sigma$ as a function of stellar mass. We find that our stellar velocity dispersion values are significantly higher ($\sim0.2$ dex) than predicted by the simulations. However, \citet{ruan2026} posit that this discrepancy in stellar dispersions could be caused by differences in methodology rather than a physically meaningful offset.

Overall, the observed diversity of kinematic behavior in the DIVE sample likely reflects a combination of several physical mechanisms rather than a single dominant process. The two kinematically misaligned galaxies in our sample both have nearby companions, suggesting that local interactions may play a role in decoupling the stellar and gas kinematic components. However, the galaxies with the highest stellar velocity dispersions do not show obvious companions, pointing toward internal processes such as stellar feedback and bursty star formation histories as a driver of dispersion-dominated kinematics in low-mass galaxies \citep{dekel1986,maclow1999,governato2010,luo2025}. Disentangling the relative contributions of these mechanisms will require larger samples of void dwarf galaxies.

\subsection{Sources of Uncertainty and Methodological Limitations} \label{subsec:limits}
We discuss several sources of uncertainty in our analysis. First, the use of \texttt{PaFit} to derive global position angles assumes axisymmetric velocity fields. This assumption is not always valid for irregular dwarfs, leading to ambiguous or unreliable position angle estimates. In such cases, we adopt visual fits, similar to the approach of \citet{bryant2019}, but these measurements are naturally subjective. We find that in several galaxies, no coherent rotation could be identified in either stellar or gas velocity fields (PA flag starting with ``nr'' in Table \ref{tab:pangles}), making it impossible to assign reliable position angles. Specifically, 7 of 16 void galaxies and 6 of 11 field galaxies show at least one component lacking rotation. We note that kinematic PAs are  derived from projected velocity fields, and $\Delta$PA does not reflect the true 3-D misalignment between the stellar and warm ionized gas momentum vectors. This is particularly true for irregular dwarf galaxies that do not follow simple disk geometry. This highlights the overall diversity of dynamical states in low-mass galaxies and shows that not all dwarfs can be meaningfully characterized in terms of symmetrized rotation. We investigate this further in Appendix \ref{app:kinemetry} where we instead use the PA results from \texttt{Kinemetry}, which takes into account the radial change in PAs of each velocity field. We find our results remain mostly consistent regardless of using either the \texttt{PaFit} or \texttt{Kinemetry} PAs.

Second, our stellar velocity dispersions represent flux-weighted averages across the respective system. Because galaxy centers dominate the flux and often exhibit higher dispersions, these averages may overestimate the global velocity dispersion. We attempt to test the effect of the flux-weighted average by instead taking an un-weighted average. We find that our stellar velocity dispersions are different by only $\sim4~\rm{km~s}^{-1}$ across the sample, suggesting that the flux-weighted averages are unlikely to explain the high stellar velocity dispersions when comparing to simulations (see Section \ref{subsec:gas-stellar_kinematics}). 

Finally, we note several additional limitations. We use Voronoi binning to achieve sufficient S/N for the stellar kinematic measurements, but this can introduce smearing of kinematic features, particularly in the low-surface brightness regions of galaxies. The SFRs derived from \Ha\ extrapolation, stellar masses from broadband photometry, and kinematics from IFU data with varying spatial coverage may also introduce systematic uncertainties when directly comparing quantities between the galaxies in our sample. Furthermore, our assessment of local environment is limited by the depth of the available redshift catalogs; faint, low-mass companions below the completeness limit may go undetected. Lastly, the small sample size ($N\sim17$ void dwarfs) limits our ability to draw any significant statistical conclusions about trends at the population level, and larger sample sizes are necessary to confirm the results presented here.

\section{Summary and Future Work} \label{sec:conc}
We investigate the stellar and warm ionized gas kinematics of $N=17$ dwarf galaxies in cosmic voids and a matched control sample of field galaxies ($N=12$), building on and updating the Dwarfs in Void Environments \citepalias[DIVE;][]{delosreyes2023} Survey. Using IFU spectroscopy and the MaNGA \dap, we measure line-of-sight velocity distributions, global rotational velocities, global velocity dispersions, stellar-gas position angle offsets, and nearby companion distances to study the kinematic properties of low-mass void galaxies. 

Our updated pipeline confirms the result from \citetalias{delosreyes2023}, who found that stars in isolated low-mass galaxies are mostly dispersion-dominated ($v_{\rm{rot},\star}/\sigma_{\star} \lesssim 1$) and interpreted this as evidence that strong tidal interactions are not needed to dynamically heat low-mass galaxies. 
Additionally, we find that:

\begin{itemize}
    \item The warm ionized gas in void low-mass galaxies is more rotation-supported than the stellar component ($v_{\rm{rot,gas}}/\sigma_{\rm{gas}} > v_{\rm{rot,\star}}/\sigma_{\rm{\star}}$), independent of environment. However, even the gas disks in these systems are only weakly rotating ($v_{\rm{rot,gas}}/\sigma_{\rm{gas}} \sim 1-3$). Furthermore, a large fraction of dwarfs (44\% void, 55\% field) show no measurable rotation in either one or both components (Table \ref{tab:pangles}), which further supports the claim that many low-mass galaxies form as dynamically hot systems.
    \item One void dwarf galaxy, DIVE-ID: 1142116, shows a stellar-gas misalignment of $\Delta\rm{PA}=136\pm18^{\circ}$ (Figure \ref{fig:paoffset_global}). Interestingly, this galaxy has at least one nearby companion in projection. We find two tentative misalignments in  DIVE-ID: 2502521 ($\Delta\rm{PA}=17\pm31^{\circ}$) and DIVE-ID: 1785212 ($\Delta\rm{PA}=35\pm37^{\circ}$).
    \item Despite their large-scale isolation, 50\% of void and 27\% of field galaxies show projected nearby companions within projected separations of $9-780$ kpc, including the galaxies with stellar-gas misalignments (Section \ref{subsec:offset}). However, no robust trends are found between $\Delta$PA and global galaxy properties (stellar mass, SFR, global kinematic measurements, and nearest neighbor distance).
    \item We find two systems (DIVE-ID: 1126100 and IC 0225) with possible kinematically decoupled cores. DIVE-ID: 866934 is identified as a marginal AGN candidate through BPT analysis done in this work. DIVE-ID: 1785212 shows an extended slow-rotating stellar component that could be evidence for a stellar halo or polar ring/disk, though we cannot rule out that this is an artifact of our spatial binning method (Section \ref{subsec:individual}). 
\end{itemize}

The observed kinematic properties of the DIVE sample point toward a combination of internal and external mechanisms shaping dwarf galaxy kinematics, rather than a single dominant process. The dispersion-dominated stellar kinematics across our sample (independent of environment) are broadly consistent with simulation predictions that old stellar populations are more dispersion-supported than gas tracers at these masses \citep{ruan2026}. The two kinematically misaligned galaxies both have nearby companions, implicating local tidal interactions or gas accretion as a possible driver of stellar-gas kinematic decoupling, despite residing in large-scale cosmic voids. This highlights that local environment may be more important than large-scale environment in shaping the kinematic structure of individual dwarf galaxies. Together, these results suggest that dwarf galaxies in voids are not kinematically different due to their large-scale environment, and the interplay between internal feedback processes and local interactions must both be considered when interpreting the kinematics of low-mass systems.

Although this study is limited by small number statistics, it provides the first spatially resolved view of stellar-gas kinematics in void dwarfs.
Future work will expand the sample size and extend this analysis to the full multiphase interstellar medium, rather than just the warm ionized medium. In particular, neutral hydrogen observations are necessary to assess whether extended H\,{\sc i} might trace larger-scale accretion. This would help us disentangle the physical drivers of the misalignments we observe, and obtain a more complete picture of the complex kinematics in low-mass galaxies.

\section*{AI Disclosure Statement}
Claude version Opus 5.5 was used to debug code, find additional literature sources, and proofread the final manuscript. None of the code generated by Claude was directly used in the analysis in this paper, and only minor wording changes were made based on suggestions from Claude. The authors reviewed and edited the content as needed and take full responsibility for the content of the published article.

\begin{acknowledgements}
L.A.B. gratefully acknowledges the support of the Massachusetts Space Grant Consortium, which provided fellowship funding that made this research possible. K.B.W. gratefully acknowledges support from Simons Foundation Award SFI-MPS-SSRFA-00012894. We also thank the anonymous referee for the helpful comments and suggestions.

Some of the data presented herein were obtained at Keck Observatory, which is a private 501(c)3 non-profit organization operated as a scientific partnership among the California Institute of Technology, the University of California, and the National Aeronautics and Space Administration. The Observatory was made possible by the generous financial support of the W. M. Keck Foundation. This research has made use of the NASA/IPAC Extragalactic Database, which is funded by the National Aeronautics and Space Administration and operated by the California Institute of Technology.

There are many communities without whom this work would not have been possible. We acknowledge that this work is rooted in Western scientific practices and is the material product of a long and complex history of settler-colonialism. L.A.B. and M.A.C.d.l.R. wish to recognize their status as settlers on the ancestral lands of the Pocumtuc Nation of the Norrwutuck community, and to recognize that the astronomical observations described in this paper were only possible because of the dispossession of Maunakea from K\=anaka Maoli. We hope to work toward a scientific practice guided by pono and a future in which we all honor the land.
\end{acknowledgements}

\facility{NED, Keck:II(KCWI)}
\software{Astropy \citep{astropy:2013, astropy:2018, astropy:2022}, VDA \citep{delosreyes2023software}, MaNGA DAP \citep{westfall2019}, VAST \citep{douglass2022}, Kinemetry/PaFit} \citep{krajnovic2006}, LiMe \citep{fernandez2024}.
\bibliographystyle{aasjournal}
\bibliography{bibliography}

\begin{appendix}
\section{Comparison with Previous DIVE Results} \label{app:comparison}
\begin{figure}[ht!]
    \centering
    \includegraphics[width=0.5\linewidth]{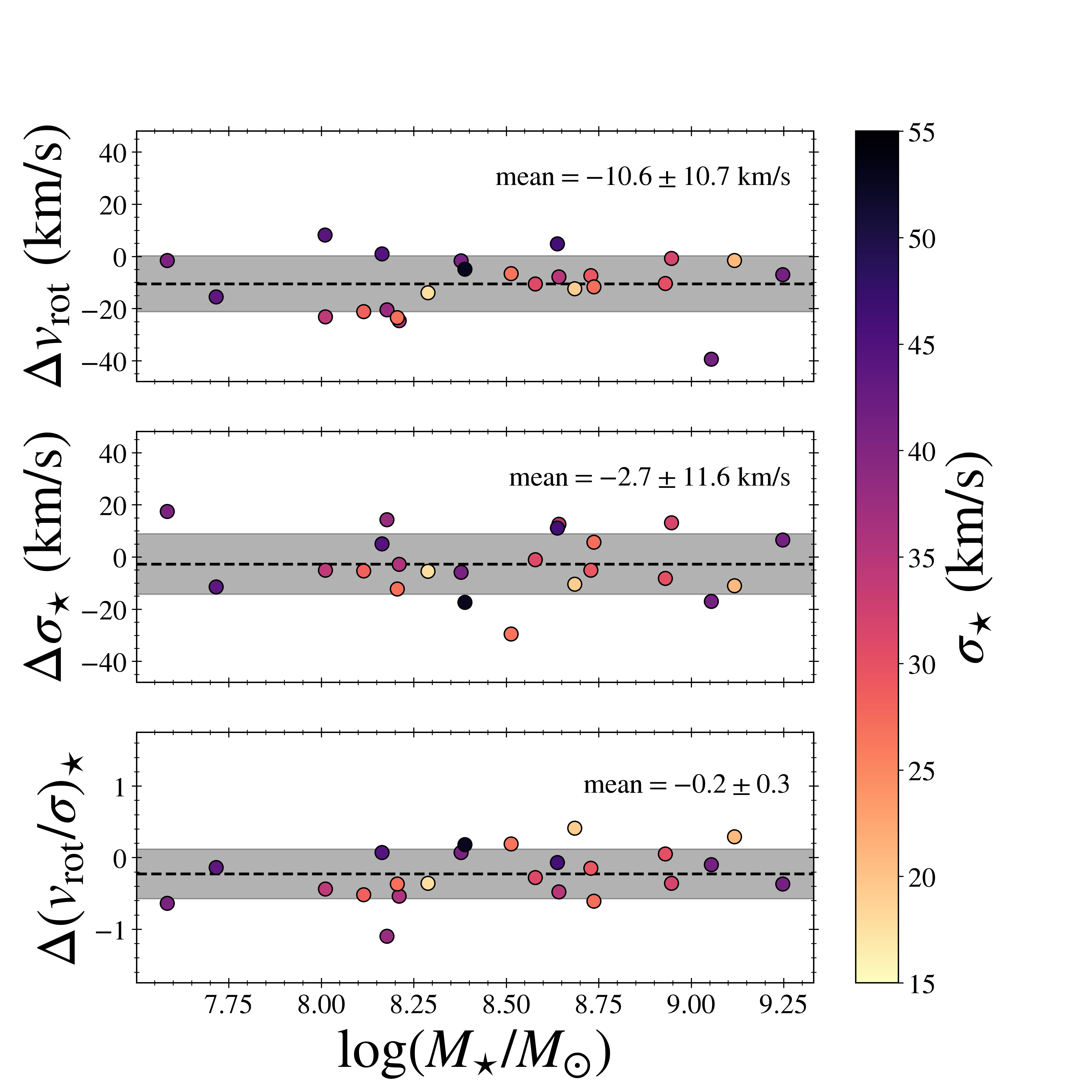}
    \caption{Comparison of stellar kinematic measurements for each galaxy derived from the MaNGA \dap\ in this work and those reported by \citetalias{delosreyes2023}. Each row shows the difference between the kinematic measurement obtained here and that of \citetalias{delosreyes2023}, plotted as a function of the stellar mass. The black solid line indicates zero difference, while the green dotted line marks the mean difference for the corresponding kinematic quantity. Points are colored by the stellar mass of each galaxy. From top to bottom: stellar rotational velocity ($v_{\rm{rot},\star}$), stellar velocity dispersion ($\sigma_\star$), and stellar rotation support $(v_{\rm{ rot}}/\sigma)_\star$.}
    \label{fig:dive_dap_comparison}
\end{figure}

Since \citetalias{delosreyes2023} focused exclusively on stellar kinematics, we developed a new analysis framework using the \dap\ to enable the measurement of both stellar and warm ionized gas kinematics for the DIVE sample. We now provide a comparison of results of global stellar kinematics between those derived by the \dap\ (this work) and those from \citetalias{delosreyes2023}. In Figure \ref{fig:dive_dap_comparison}, we show the differences between these two methods (i.e., the \citetalias{delosreyes2023} values subtracted from the \dap-derived values) for $v_{\rm{rot},\star}$ (top), $\sigma_{\star}$ (middle), and $(v_{\rm{rot}}/\sigma)_{\star}$ (bottom) as a function of stellar mass. The colorbar represents the stellar velocity dispersion, and the black dotted line represents the mean of the differences for the respective kinematic component, while the shaded regions show 1$\sigma$ offsets from the mean. On average, the $v_{\rm{rot}}$ are $10.6\pm10.7~\rm{km~s}^{-1}$ lower, the $\sigma_{\star}$ are $2.7\pm11.6~\rm{km~s}^{-1}$ lower, and the $(v_{\rm{rot}}/\sigma)_{\star}$ values are lower by $0.2\pm0.3$ when using the \dap. The average stellar velocity difference is comparable to the scatter, whereas the average dispersion differences are small compared to the scatter. 

The offsets in kinematics between the values reported in this work and those reported in \citetalias{delosreyes2023} could be due to a number of procedural differences. For example, in this modified version of the \dap\, we set the continuum S/N (used to bin the stellar kinematic maps) calculation by dividing the mean flux by the standard deviation of the flux in each spectrum, whereas \citetalias{delosreyes2023} follows the formula for the continuum S/N defined by \citet{rosales-ortega2012}. The analysis in this work also makes use of the XSL simple stellar population models, while \citetalias{delosreyes2023} used the MILES stellar library of single stellar population models (\citealt{sanchez2006}; \citealt{falconbarroso2011}; \citealt{vazdekis2016}). The XSL stellar templates have a resolution of $\sim13~\rm{km~s}^{-1}$ whereas the MILES stellar templates have a resolution of $\sim71~\rm{km~s}^{-1}$, yet the dispersion offsets are on average $\sim2.7\rm{km~s}^{-1}$. Finally, since the biggest difference is in $v_{\rm{rot}}$, we consider the possibility of a wavelength mismatch between the two templates; however, both templates report their wavelengths in air. While future work is needed to understand the cause for these discrepancies, we note the qualitative picture remains unchanged with either analysis method; both analyses largely produce stellar kinematics that are dispersion-dominated.

\section{Galaxy Maps} \label{app:maps}
\begin{figure*}[ht!]
    \centering
    {\includegraphics[width=\textwidth]{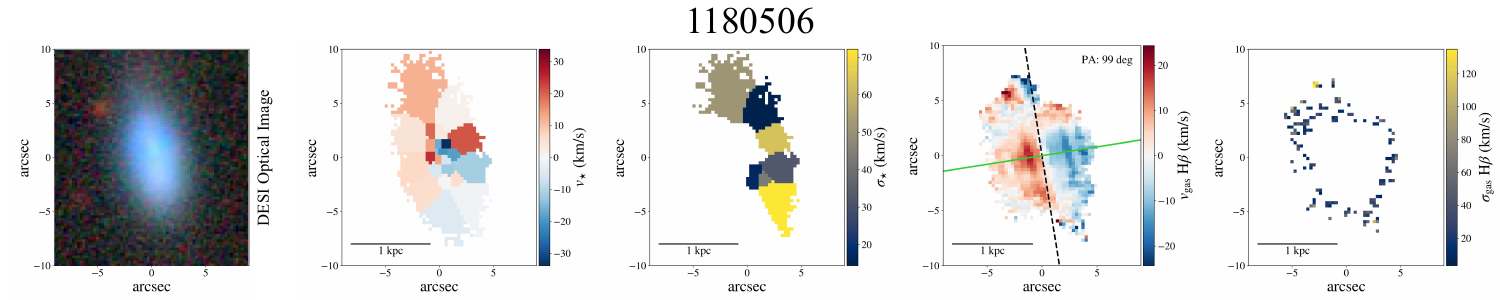}}\\
    \vspace{2em}
    {\includegraphics[width=\textwidth]{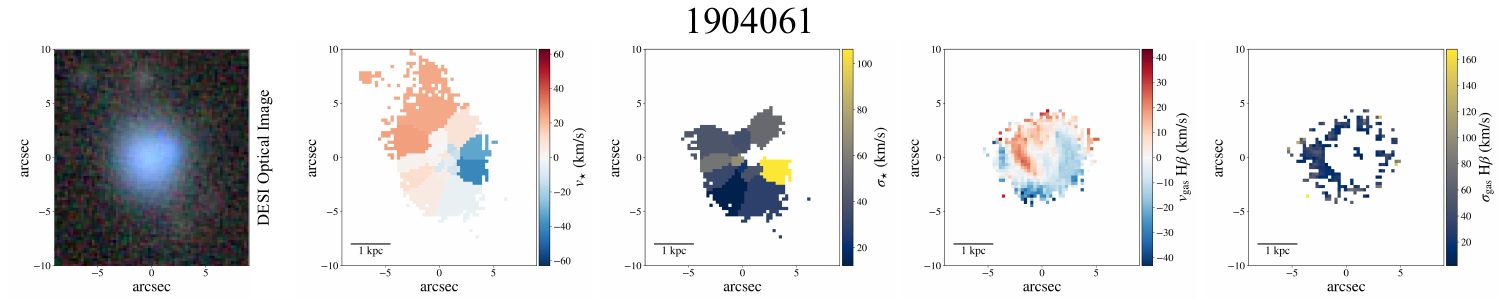}}\\
    \vspace{2em}
    {\includegraphics[width=\textwidth]{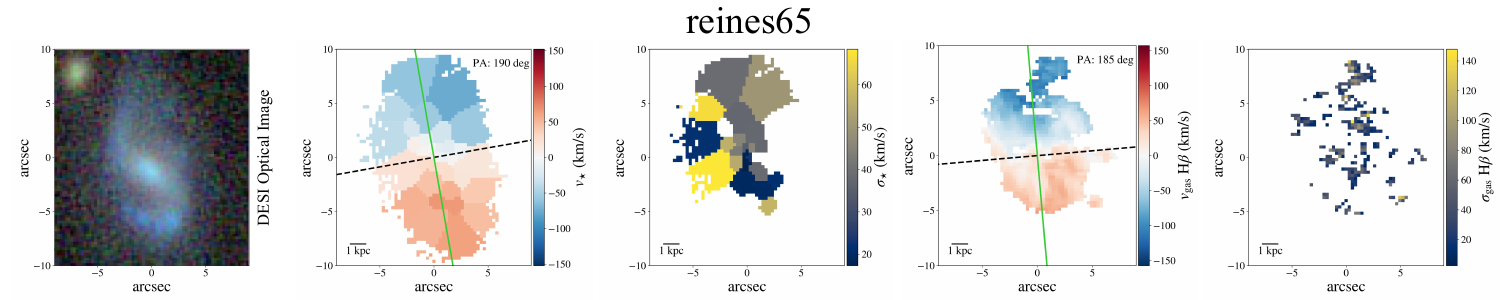}}\\
    \caption{Example maps showing (from left to right): DESI optical image, stellar velocity map, stellar velocity dispersion map, \Hb\ velocity map, and \Hb\ velocity dispersion map. Each row represents a different galaxy with the corresponding DIVE-ID labeled at above the stellar velocity dispersion map.}
    \label{fig:example_maps}
\end{figure*}

This appendix presents the full set of kinematic maps for the galaxies analyzed in this work. Each row in Figure \ref{fig:example_maps} corresponds to an individual galaxy. From left to right, the panels show the white-light image, stellar velocity map, stellar velocity dispersion map, \Hb\ velocity map, and \Hb\ velocity dispersion map. For galaxies exhibiting coherent rotation, the position angles are overlaid (in green) on the corresponding velocity maps. The complete figure set containing maps for all the galaxies is available in the online journal. 

\section{Emission Line Fluxes} \label{app:emline}
Table \ref{tab:emline} lists the optical emission line fluxes measured from the integrated SDSS spectra for the galaxies in our sample. These values are obtained from the SDSS SAS and correspond to the spectra integrated of the central 3\arcsec\ region of each galaxy. The emission lines measurements are used throughout this work for BPT classifications and estimates on dust attenuation.

% ------- EMISSION LINE TABLE ------- % 
\begin{deluxetable}{lcccccc}
\tablecolumns{7} 
\tablecaption{Emission line fluxes of integrated SDSS spectra. \label{tab:emline}} 

\tablehead{
\colhead{DIVE-ID} & \colhead{\Ha} & \colhead{\Hb} & \colhead{\oiii~$\lambda$5007} & \colhead{[$\textrm{N}\scriptstyle\mathrm{~II}$]~$\lambda$6584} & \colhead{[$\textrm{O}\scriptstyle\mathrm{~I}$]~$\lambda$6300} & \colhead{[$\textrm{S}\scriptstyle\mathrm{~II}$]~$\lambda\lambda$6717,6731}}
\startdata
\hline
\multicolumn{7}{c}{Void dwarf galaxies} \\ 
\hline
1180506    & $2580.55 \pm 18.55$ & $953.76 \pm 7.64$ & $5961.53 \pm 38.35$ & $30.48 \pm 1.23$ & $16.89 \pm 1.29$  & $137.74 \pm 2.27$\\
281238     & $362.58 \pm 4.14$ & $137.63 \pm 3.44$ & $346.04 \pm 4.76$ & $13.81 \pm 1.28$ & $5.06 \pm 1.44$  & $43.12 \pm 2.06$\\
1904061    & --- & --- & --- & --- & --- & ---\\
821857     & $950.11 \pm 8.13$ & $332.65 \pm 4.79$ & $1049.81 \pm 9.83$ & $25.58\pm1.26$ & $13.42 \pm 1.41$  & $113.85 \pm 2.44$\\
1158932    & $911.39 \pm 8.11$ & $301.81 \pm 4.25$ & $1287.44 \pm 11.92$ & $21.89\pm1.17$ & $14.04 \pm 1.37$  & $103.03 \pm 2.50$\\
866934     & $2007.53 \pm 16.18$ & $620.60 \pm 6.32$ & $4282.94 \pm 31.71$ & $34.62\pm1.33$ & $17.62 \pm 1.38$  & $125.15 \pm 2.28$\\
825059     & $1300.93 \pm 9.50$ & $414.62 \pm 4.85$ & $1188.04 \pm 10.32$ & $103.4\pm1.99$ & $29.16 \pm 1.77$  & $269.21 \pm 3.41$\\
2502521    & $579.63 \pm 5.37$ & $192.11 \pm 3.43$ & $800.69 \pm 7.84$ & $19.46\pm1.26$ & $7.62 \pm 1.30$  & $70.90 \pm 2.06$\\
1228631    & $1738.35 \pm 13.00$ & $520.73 \pm 6.16$ & $2098.95 \pm 16.14$ & $62.83\pm1.63$ & $34.00 \pm 1.60$  & $267.60 \pm 3.30$\\
1876887    & $2527.98 \pm 17.49$ & $836.25 \pm 8.58$ & $2760.85 \pm 26.36$ & $109.84\pm2.52$ & $46.92\pm 2.22$  & $383.69 \pm 4.42$\\
1246626    & $1004.92 \pm 9.51$ & $311.00 \pm 4.35$ & $1336.76 \pm 11.45$ & $20.63\pm1.19$ & $17.33 \pm 1.26$  & $102.37 \pm 2.40$\\
1142116    & $766.01 \pm 8.22$ & $242.00 \pm 5.13$ & $602.90 \pm 8.31$ & $58.58\pm2.94$ & $26.29 \pm 2.95$  & $193.19 \pm 4.90$\\
955106     & $11290.90 \pm 85.04$ & $3448.85 \pm 27.11$ & $11184.07 \pm 80.00$ & $907.03\pm9.33$ & $143.33 \pm 4.95$  & $1558.69 \pm 14.03$\\
1063413    & $517.99 \pm 5.01$ & $164.35 \pm 3.65$ & $535.56 \pm 6.34$ & $22.32\pm1.4$ & $11.58 \pm 1.32$  & $97.87 \pm 2.81$\\
1074435    & $574.48 \pm 7.19$ & $177.88 \pm 4.24$ & $558.10 \pm 8.00$ & $86.83\pm2.68$ & $40.38 \pm 2.75$ & $246.72 \pm 4.56$\\
1280160    & $2599.44 \pm 18.47$ & $694.07 \pm 8.19$ & $1958.64 \pm 16.80$ & $224.43\pm3.82$ & $55.46 \pm 2.98$ & $592.70 \pm 6.61$\\
1126100    & $9800.99 \pm 85.35$ & $2711.38 \pm 26.05$ & $4740.32 \pm 41.34$ & $1801.86\pm16.79$ & $124.54 \pm 6.42$ & $1725.11 \pm 17.95$\\
\hline
\multicolumn{7}{c}{Field (control) dwarf galaxies} \\ 
\hline
1785212    & $1136.58 \pm 10.57$ & $348.08 \pm 5.13$ & $962.72 \pm 10.65$ & $89.40\pm2.29$ & $23.04 \pm 2.04$ & $245.53 \pm 4.08$\\
1782069    & $510.88 \pm 6.18$ & $160.90 \pm 3.85$ & $262.04 \pm 5.03$ & $87.10\pm2.49$ & $16.18 \pm 2.01$ & $189.04 \pm 4.02$\\
Pisces A   & --- & --- & --- & --- & --- & ---\\
Pisces B   & --- & --- & --- & --- & --- & ---\\
SDSS J0133+1342 & $3342.00 \pm 35.34$ & $1097.29 \pm 11.26$ & $3787.65 \pm 42.46$ & $32.48\pm1.56$ & $17.88 \pm 1.78$ & $153.77 \pm 2.68$\\
AGC 112504 & $455.74 \pm 4.69$ & $156.74 \pm 3.24$ & $552.93 \pm 6.12$ & $12.71\pm1.73$ & $8.02 \pm 1.72$ & $68.25 \pm 2.20$\\
UM 240     & $1510.07 \pm 11.58$ & $433.69 \pm 5.65$ & $1577.08 \pm 14.25$ & $57.93\pm1.66$ & $13.71 \pm 1.34$ & $197.50 \pm 2.91$\\
SHOC 150   & $952.13 \pm 9.13$ & $303.89 \pm 5.40$ & $1349.02 \pm 12.84$ & $47.80\pm1.88$ & $17.48 \pm 1.79$ & $130.89 \pm 3.06$\\
LEDA 3524  & $2289.72 \pm 16.52$ & $661.33 \pm 6.76$ & $3322.69 \pm 24.24$ & $61.22\pm1.56$ & $29.49 \pm 1.49$ & $238.11 \pm 3.21$\\
LEDA 101427 & $9385.58 \pm 62.27$ & $3042.37 \pm 25.40$ & $12312.47 \pm 91.75$ & $421.61\pm5.67$ & $68.00 \pm 3.55$ & $837.45 \pm 8.84$\\
IC 0225    & $3609.89 \pm 16.96$ & $1005.19 \pm 6.01$ & $1070.76 \pm 6.66$ & $767.54\pm3.83$ & $65.98 \pm 1.78$ & $1010.73 \pm 4.91$\\
reines65   & $55.15 \pm 1.70$ & $16.48 \pm 1.87$ & $20.51 \pm 1.86$ & $9.47\pm1.09$ & $2.41 \pm 1.08$ & $28.77 \pm 1.84$\\
[1ex] 
\enddata

\tablecomments{
SDSS optical emission line fluxes from spectra integrated over the central 3\arcsec\ of each galaxy. All emission line fluxes are in units of $\times10^{-17}~\rm{erg~s}^{-1}~\rm{cm}^{-2}$.}
\end{deluxetable}
% ------- END EMISSION LINE TABLE ------- %

\clearpage
\section{Comparison with Kinemetry} \label{app:kinemetry}
\begin{figure*}[ht!]
    \centering
     {\includegraphics[width=0.9\textwidth]{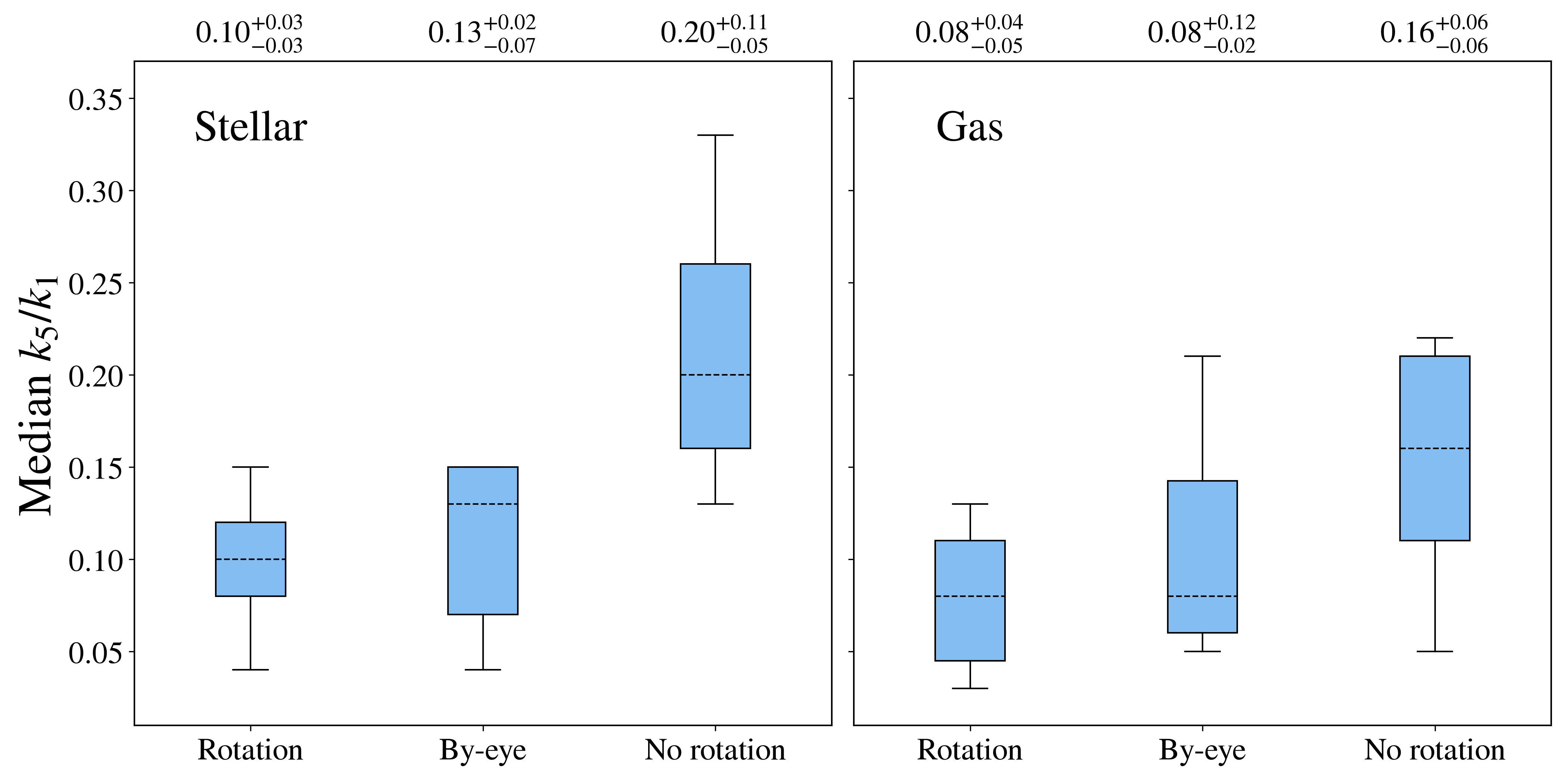}}
    \caption{Boxplot distributions of median $k_5/k_1$ values for the stellar (left panel) and warm ionized gas (right panel) components separated by reliability or method of the PA fit (see Table \ref{tab:pangles}). Median values of median $k_5/k_1$ are shown above each boxplot with 16th and 84th percentile as the lower and upper limits, respectively.}
    \label{fig:boxplots}
\end{figure*}

In Section \ref{subsec:limits}, we outline a few methodological limitations affecting the results of this study. Here, we focus on the use of \texttt{PaFit} to measure the PAs of the stellar and warm ionized gas velocity fields. By design, \texttt{PaFit} assumes each velocity field is well-represented by a symmetric disk model; however, we note that some of the velocity fields in our sample exhibit non-symmetric rotation (e.g., clumps, multiple kinematic components, etc.), and the symmetrized PA from \texttt{PaFit} could be a combination of several PAs. We address this by comparing our \texttt{PaFit} results with the PAs measured from \texttt{Kinemetry}, which takes into account the changes in PA at various radii while measuring higher-order terms through Fourier expansion of the LOSVD. For each velocity map, we first measure the deviation from a symmetric disk using the $k_5/k_1$ ratio \citep{krajnovic2006, krajnovic2008}. We report the median $k_5/k_1$ of the stellar and warm ionized gas components in each galaxy in Table \ref{tab:kinemetry}, respectively. Figure \ref{fig:boxplots} shows the distributions of the median $k_5/k_1$ of the stellar (left) and gas (right) components for the entire sample separated by how the PA was determined (same as the PA flags from Table \ref{tab:pangles}). Above each boxplot we give an estimate of the median value of median $k_5/k_1$ with 16th and 84th percentiles as lower and upper limits, respectively. We find that the galaxies with \texttt{PaFit} PA flags of ``good'' (rotation) and ``by-eye'' have lower $k_5/k_1$ ratios than those flagged as ``nr'' (for ``no-rotation''), suggesting that the adopted PAs (either from \texttt{PaFit}, ``by-eye'', or \texttt{Kinemetry} PA fits) in this work are mostly applied to galaxies that are on average represented by a symmetric disk. 

\begin{figure*}[ht]
    \centering
     {\includegraphics[width=\textwidth]{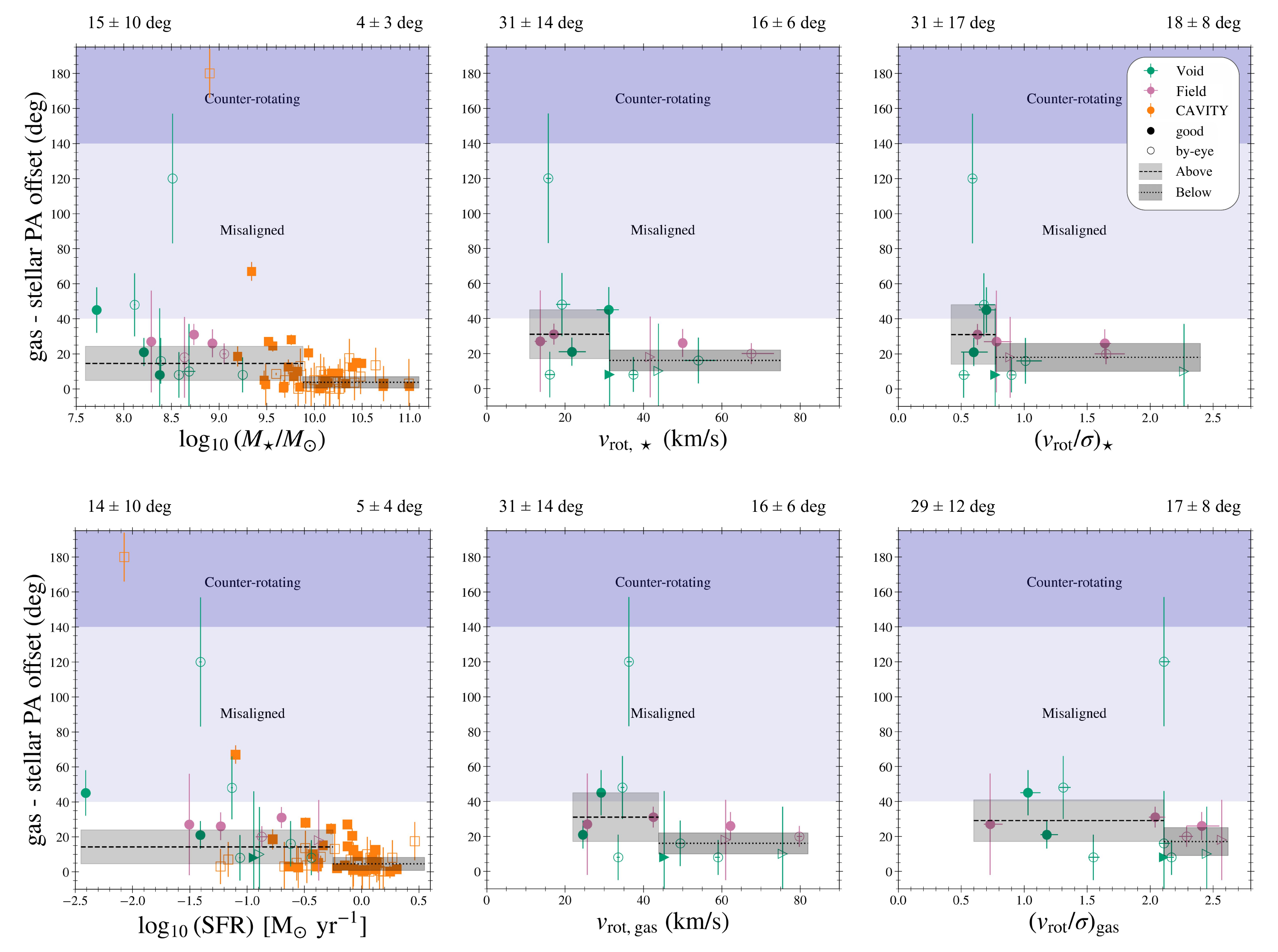}}
    \caption{Same as Figure \ref{fig:paoffset_global} except the measured PAs here are from Kinemetry.}
    \label{fig:paoffset_global_kinemetry}
\end{figure*}

We also recreate a similar version of Figure \ref{fig:paoffset_global} using the median PA across each galaxy for the stellar and warm ionized gas components measured with \texttt{Kinemetry}. Figure \ref{fig:paoffset_global_kinemetry} shows the $\Delta\rm{PA}$ as a function of several galaxy properties. We find that 12 of 14 galaxies have consistent $\Delta\rm{PA}$ measurements within error bars between \texttt{PaFit}/``by-eye'' and \texttt{Kinemetry}. For the other two galaxies, DIVE-ID: 281238 and DIVE-ID: 866934, the $\Delta\rm{PAs}$ change by $\sim40^{\circ}$. DIVE-ID: 281238 has what appears to be a misaligned stellar inner and outer component; however, we cannot rule out that the appearance of multiple components is caused by the few number of bins (26 spatial bins) in which we sample the stellar LOSVD. DIVE-ID: 866934 has what appears to be a central component in the gas velocity field that is misaligned from the outer component by $\sim 40^{\circ}$; interestingly this galaxy has a nearby companion at a projected distance $\sim9$ kpc and marginally lies in the AGN part of the \sii\ BPT diagram. We find that the scatter in each galaxy property does increase with the \texttt{Kinemetry} PA fits, especially in the below-median bins; however, as with Figure \ref{fig:paoffset_global}, our small sample sizes do not allow us to report trends on these results.

% ------- KINEMETRY TABLE ------- % 
\begin{deluxetable}{lcc}
\tablecolumns{3}
\tablecaption{Median $k_5/k_1$ measurements. \label{tab:kinemetry}}

\tablehead{
\colhead{DIVE-ID} & \colhead{$(k_5/k_1)_{\star}$} & \colhead{$(k_5/k_1)_{\rm{gas}}$}}
\startdata
\hline
\multicolumn{3}{c}{Void dwarf galaxies} \\ 
\hline
1180506 & $0.16\pm0.12$ & $0.11\pm0.09$\\
281238 & $0.09\pm0.04$ & $0.04\pm0.02$\\
1904061 & $0.13\pm0.05$ & $0.22\pm0.16$\\
821857 & $0.14\pm0.07$ & $0.06\pm0.04$\\  
1158932 & $0.43\pm0.14$ & $0.16\pm0.13$\\
866934& $0.13\pm0.04$ & $0.21\pm0.13$\\
825059 & $0.11\pm0.02$ & $0.09\pm0.07$\\
2502521 & $0.13\pm0.02$ & $0.11\pm0.09$\\
1228631 & $0.15\pm0.03$ & $0.25\pm0.12$\\
1876887 & $0.26\pm0.21$ & $0.06\pm0.02$\\
1246626 & $0.15\pm0.05$ & $0.12\pm0.09$\\
1142116 & $0.07\pm0.04$ & $0.32\pm0.05$\\
955106 & $0.11\pm0.03$ & $0.10\pm0.04$\\
1063413 & $0.07\pm0.04$ & $0.07\pm0.02$\\
1074435 & --- & ---\\
1280160 & $0.20\pm0.08$ & $0.10\pm0.08$\\
1126100 & $0.06\pm0.02$ & $0.06\pm0.02$\\
\hline
\multicolumn{3}{c}{Field (control) dwarf galaxies} \\ 
\hline
1785212 & $0.14\pm0.07$ & $0.13\pm0.05$\\
1782069 & $0.04\pm0.01$ & $0.03\pm0.01$\\
Pisces A & $0.15\pm0.03$ & $0.11\pm0.08$\\
Pisces B & $0.16\pm0.10$ & $0.85\pm0.55$\\
SDSS J0133+1342 & --- & ---\\
AGC 112504 & $0.33\pm0.23$ & $0.21\pm0.18$\\
UM 240 & $0.10\pm0.03$ & $0.18\pm0.15$\\
SHOC 150 & $0.08\pm0.03$ & $0.03\pm0.01$\\
LEDA 3524 & $0.12\pm0.04$ & $0.05\pm0.03$\\
LEDA 101427 & $0.22\pm0.13$ & $0.05\pm0.02$\\
IC 0225 & $0.10\pm0.02$ & $0.12\pm0.07$\\
reines65 & $0.04\pm0.02$ & $0.06\pm0.03$\\
[1ex] 
\enddata

\end{deluxetable}
% ------- END KINEMETRY TABLE ------- %

\end{appendix}

\end{document}